%% file: paper.tex
\documentclass[aps,pra,reprint,raggedbottom,floatfix,amsmath,amssymb,superscriptaddress,longbibliography]{revtex4-2}

\usepackage{graphicx}% figures
\usepackage{url}
\usepackage{color}
\usepackage{xr-hyper}
\usepackage[colorlinks=true,citecolor=blue,linkcolor=blue,urlcolor=blue,breaklinks=true]{hyperref}
\usepackage{orcidlink}
\usepackage{bm}
\usepackage{mathrsfs}
\usepackage{mathtools}
\graphicspath{{Figures/}}
\input{supplement-labels.tex}
\newcommand{\suppref}[1]{\ref*{supp-#1}}

\newcommand{\Tr}{\operatorname{Tr}}
\newcommand{\dd}{\mathrm{d}}
\newcommand{\hc}{\mathrm{H.c.}}
\newcommand{\textcell}[1]{{\raggedright #1\par}}
\newcommand{\smat}[1]{\begin{psmallmatrix*}[r]#1\end{psmallmatrix*}}

\begin{document}

	\title{Distinguishing the Mechanisms of Mean-Orbit Alignment, Relative Noise Reduction, and Quantum Correlations in Driven Mechanical Oscillators}

	\author{Xiao-Wei~He\,\orcidlink{0009-0008-1696-6666}}
	\affiliation{Department of Physics, College of Science, Yanbian University, Yanji, Jilin 133002, China}
	\affiliation{Institute of Quantum Science and Technology, Yanbian University, Yanji, Jilin 133002, China}
	\author{Zheng-Yang~Wang\,\orcidlink{0009-0009-0947-1136}}
	\affiliation{Department of Physics, College of Science, Yanbian University, Yanji, Jilin 133002, China}
	\affiliation{Institute of Quantum Science and Technology, Yanbian University, Yanji, Jilin 133002, China}
	\author{Je-Hyung~Kim\,\orcidlink{0000-0002-6894-9285}}
	\affiliation{Department of Physics, Ulsan National Institute of Science and Technology, Ulsan 44919, Republic of Korea}
	\author{Xue~Han\,\orcidlink{0009-0000-3324-7462}}\email{xuehan@ybu.edu.cn} % Xue Han is a Corresponding author.
	\affiliation{Department of Physics, College of Science, Yanbian University, Yanji, Jilin 133002, China}
	\affiliation{Institute of Quantum Science and Technology, Yanbian University, Yanji, Jilin 133002, China}
	\affiliation{Department of Physics, Ulsan National Institute of Science and Technology, Ulsan 44919, Republic of Korea}
	\author{Hong-Fu~Wang\,\orcidlink{0000-0002-6778-6330}}\email{hfwang@ybu.edu.cn} % Hong-Fu Wang is also a Corresponding author.
	\affiliation{Department of Physics, College of Science, Yanbian University, Yanji, Jilin 133002, China}
	\affiliation{Institute of Quantum Science and Technology, Yanbian University, Yanji, Jilin 133002, China}
	\affiliation{Institute for Interdisciplinary Quantum Information Technology, Jilin Engineering Normal University, Changchun, Jilin 130052, China}
	\affiliation{Jilin Engineering Laboratory for Quantum Information Technology, Changchun, Jilin 130052, China}
	\author{Shou~Zhang\,\orcidlink{0009-0006-5134-5203}}\email{szhang@ybu.edu.cn} % Shou Zhang is also a Corresponding author.
	\affiliation{Department of Physics, College of Science, Yanbian University, Yanji, Jilin 133002, China}
	\affiliation{Institute of Quantum Science and Technology, Yanbian University, Yanji, Jilin 133002, China}

	\begin{abstract}
		Mechanical quantum interfaces and multimode quantum devices rely on coordinated motion and control of quantum correlations among mechanical oscillators. For oscillators with unequal frequencies and damping rates, it remains unclear how the controls that align the mean orbits and reduce relative noise also affect entanglement and steering. We study a two-cavity electromechanical system in which the main cavity couples to the mechanical common mode and the auxiliary cavity couples to the differential mode. The analysis combines independent static compensation forces, four-mode startup dynamics, and a Floquet--Lyapunov calculation of the periodic covariance. In the reference state of common forced oscillation, the relative-motion error remains small, and entanglement and two-way Gaussian steering persist throughout the period. After the auxiliary pump is turned off and the system is rebalanced, the minimum full synchronization measure drops from about $0.984$ to $0.061$. With the blue pump off, the common forced oscillation ceases, the logarithmic negativity and both Gaussian steering measures vanish, and the relative-motion error remains small. These comparisons distinguish the roles of mean-force compensation, differential-mode dissipation, and common-mode squeezing. The results give testable criteria for controlling mechanical motion and preparing quantum states through collective coordinates.
	\end{abstract}
	\keywords{Cavity electromechanical system, quantum synchronization, Floquet--Lyapunov dynamics, entanglement, Gaussian steering}

	\maketitle

	\section{Introduction}
	Cavity optomechanics combines displacement measurement, dynamical backaction, and noise engineering in one device~\cite{AspelmeyerRMP2014a,ClerkRMP2010}. Its microwave implementation uses a capacitor to couple mechanical motion to a superconducting resonator~\cite{RegalNP2008}. Ground-state cooling and single-phonon control bring micromechanical modes into the quantum regime~\cite{OconnellN2010,TeufelN2011a}. Coherent transfer and storage protocols use mechanical motion as a quantum memory~\cite{PalomakiN2013,LiuNQI2023,BozkurtNP2023}. The low-noise operation of high-coherence membranes extends the coherence time and widens the usable coupling range~\cite{SeisNC2022,YoussefiNP2023}. To further coordinate multiple mechanical oscillators, one needs to control both their mean motion and their quantum fluctuations. Synchronization has been observed in nanoelectromechanical and remote optomechanical systems~\cite{MathenyPRL2014,LiPRL2022}. Mari et al. introduced the second-moment measure of complete synchronization, termed full synchronization here, using the relative quadratures~\cite{MariPRL2013a}. The fluctuation measure used here evaluates the same second moments after subtracting the mean motion. Information-theoretic methods further connect synchronization with the information structure of the state~\cite{JaseemPRR2020}. Dissipative oscillator networks link synchronization with collective relaxation and correlations~\cite{GiorgiPRA2012a,ManzanoSR2013a}. Quantum resonance, synchronization blockade, and squeezing-assisted locking~\cite{LorchPRL2016,LorchPRL2017,SonarPRL2018}, together with voltage control, periodic modulation, and tailored transients~\cite{LiPRE2016,QiaoPRA2020a,ImpensSR2023}, provide different synchronization mechanisms. The relationship between synchronization and correlations depends on the dynamics and the observable used to quantify synchronization~\cite{YingPRA2014,RouletPRL2018}.

	Pulsed interactions and output-field detection provide routes to preparing and verifying mechanical quantum states~\cite{HoferPRA2011,PalomakiS2013,GenesPRA2008}. Reservoir engineering prepares mechanical squeezing by cooling a Bogoliubov mode~\cite{TanPRA2013,KronwaldPRA2013a}, and single-cavity dissipation can extend this mechanism to two-mode mechanical squeezing and entanglement~\cite{WoolleyPRA2014a}. Microwave electromechanical experiments have demonstrated steady-state entanglement of two oscillators~\cite{Ockeloen-korppiN2018a}. Related experiments have prepared entangled multiphonon states in separate resonators~\cite{ChouNC2025} and demonstrated two-mode squeezing of thermomechanical fluctuations~\cite{PatilPRL2015}. Entanglement and Gaussian steering obey different criteria, and their responses to feedback, squeezed input, and parametric amplification may also differ~\cite{DuanPHCREVEWETTERS2000,WisemanPRL2007a,KogiasPRL2015b,PengPRA2023,WeiAQT2024}. Two-cavity engineered reservoirs can tune mechanical steering~\cite{LiaoPRA2020}, and a single cavity can also prepare mechanical entanglement and steering by cooling two Bogoliubov modes~\cite{GuoPRR2023}. Recent squeezed optomechanical systems further tune asymmetric steering by means of phase-controlled noise flow~\cite{JiaoPRA2025}. Coherent feedback combined with Coulomb coupling can enhance mechanical entanglement and fluctuation synchronization, while backward Brillouin scattering can enable simultaneous mechanical cooling and synchronization~\cite{MekonnenOC2026,ChenPS2025}. Related work on hybrid magnonic systems has explored the generation and control of nonclassical states, including two-magnon entanglement generated by a two-tone qubit drive~\cite{YangPRA2026,HanAOS2025}. Collective coupling can form bright and dark modes~\cite{MasselNC2012}, and frequency modulation and synthetic magnetic fields can ease the cooling limits caused by dark modes~\cite{BaiPRA2021,WangOE2024}. Frequency modulation can also generate dissipative two-mode mechanical squeezing~\cite{ZhangAQT2022a}, while voltage modulation can jointly tune cooling and synchronization~\cite{WangEQT2023a}. For oscillators with unequal frequencies and damping rates, a common drive fixes the response frequency, while radiation pressure shifts the orbit centers and coupling to dissipative reservoirs sets the relative noise. How do mean-force compensation, differential-mode dissipation, and common-mode squeezing each affect the relative-motion error and quantum correlations of a phase-aligned forced oscillation with nonzero amplitude?

	In an electromechanical system with two microwave cavities, we use a two-tone drive of the main cavity to generate a common radiation-pressure beat and to prepare common-mode squeezing, use an auxiliary cavity with opposite-sign coupling to cool the differential mode, and use two DC electrodes to balance the period-averaged radiation forces. The study identifies the common forced oscillation through the finite amplitudes of the mean orbits, their phase difference, and the standard deviation of the relative-phase fluctuations, decomposes its relative-motion error using $S_C^{-1}-1$, and tests entanglement and two-way Gaussian steering in the same period. The local weak-coupling elimination of the auxiliary cavity retains its induced noise, while the Floquet--Lyapunov equation treats the periodic main-cavity dynamics~\cite{ReiterPRA2012,cernotikPRA2015,QiuPRA2019,PietikainenNJP2020c}, and the empty-cavity startup calculation retains all four modes. Building on reservoir-engineering routes to mechanical quantum correlations~\cite{LiaoPRA2020,GuoPRR2023}, we use pump switch-off, DC rebalancing, and coupling-mismatch calculations to identify how each control acts on the mean orbit and the fluctuations and to quantify the resulting error budget.

	\section{Model and Periodic Gaussian Dynamics}
	\label{sec:model}

	\begin{figure*}[t]
		\centering\includegraphics[width=.94\textwidth,height=.38\textheight,keepaspectratio]{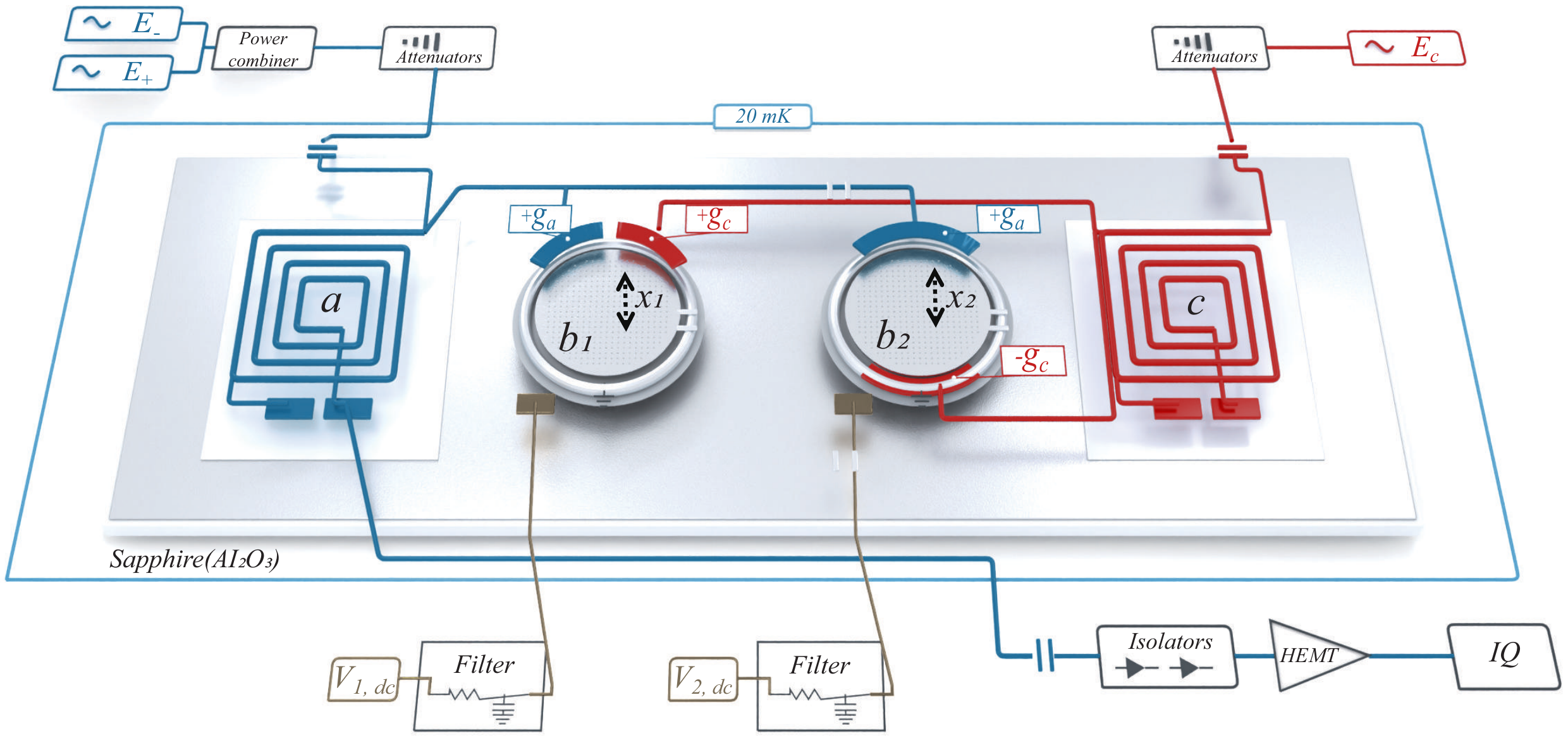}
		\caption{Four-mode cavity electromechanical system. The main cavity $a$ couples to the mechanical oscillators $b_1,b_2$ with the same sign, and its drive frequencies are $\omega_{a0}\mp\Omega$. The auxiliary cavity $c$ couples to the two oscillators with opposite signs and is driven at $\omega_{cp}=\omega_c^{(0)}-\Omega$ at the reference point. With $x_1,x_2$ defined along the same positive displacement direction, the two frequency gradients of the auxiliary cavity have opposite signs. Two filtered DC biases $V_{1,\mathrm{dc}},V_{2,\mathrm{dc}}$ provide different compensation forces. The two main-cavity tones are combined and attenuated, and the auxiliary tone enters through a separate attenuated line. The output passes through two isolators and a high-electron-mobility transistor (HEMT) amplifier for in-phase and quadrature (IQ) detection. Eliminating the fast auxiliary cavity fluctuations gives the effective dynamics of the main cavity and the two mechanical modes.}
		\label{fig1}
	\end{figure*}

	The cavity fields change both the mean motion and the fluctuations of the two mechanical oscillators. Two independent DC electrodes balance the period-averaged radiation forces. To test these effects separately, the device in Fig.~\ref{fig1} connects the two oscillators to two microwave resonant circuits. For the same positive displacement direction, the two frequency responses of the main cavity $a$ have the same sign, so this cavity couples to the common mode. The two frequency responses of the auxiliary cavity $c$ have opposite signs, so this cavity couples to the differential mode. Massel et al. observed collective bright modes and long-lived dark modes in a single microwave cavity, showing that mechanical dissipation depends on the projection of the collective displacement along the cavity coupling direction~\cite{MasselNC2012}. The auxiliary cavity adds a tunable dissipative channel that couples directly to the differential mode. Unequal frequencies and damping mix the two collective coordinates, so below we test the roles of the two channels by changing the auxiliary pump and the mechanical frequency difference. The intensity beat of the two-tone main-cavity drive provides a periodic radiation force, and the linearized cavity interaction controls the common-mode fluctuations. The red sideband of the auxiliary cavity transfers differential-mode excitation to the microwave cavity, where the excitation is lost through cavity decay. Two filtered DC electrodes separately adjust the mean forces on the oscillators. The main-cavity drives share a combining and attenuation chain. The independently attenuated auxiliary drive sets the cooling strength, and output isolation and cryogenic amplification form the IQ measurement chain.

	The displacement of oscillator $j$ is $x_j=x_{\mathrm{zpf},j}(b_j+b_j^\dagger)$, where $x_{\mathrm{zpf},j}=\sqrt{\hbar/(2m_j\omega_j)}$, and the effective mass and frequency are $m_j$ and $\omega_j$, respectively. Expanding the cavity resonance frequency near the reference position gives $\omega_\mu(x_1,x_2)\simeq\omega_\mu^{(0)}+\sum_j(\partial\omega_\mu/\partial x_j)_0x_j$, and we define the single-photon coupling rate
	\begin{equation}
		g_{\mu j}=x_{\mathrm{zpf},j}\left.\frac{\partial\omega_\mu}{\partial x_j}\right|_0,\qquad \mu=a,c.
		\label{equ001}
	\end{equation}
	We take equal coupling amplitudes for the two oscillators. Their couplings to the main cavity are both $g_a$, while the couplings of oscillators 1 and 2 to the auxiliary cavity are $g_c$ and $-g_c$, respectively. After defining the positive directions of the two displacements to be the same, the frequency gradients in Eq.~\eqref{equ001} determine this sign structure. Therefore, the electrode positions and the cavity mode distributions determine the collective coordinates acted on by each cavity.

	The static force $F_{j,\mathrm{dc}}$ produces the potential energy $-F_{j,\mathrm{dc}}x_j$. After defining $f_j=-F_{j,\mathrm{dc}}x_{\mathrm{zpf},j}/\hbar$ and omitting the constant zero-point energy, the full Hamiltonian is written as
	\begin{align}
		H(t)/\hbar={}&\sum_{\mu=a,c}\omega_\mu^{(0)}c_\mu^\dagger c_\mu+\sum_j\omega_jb_j^\dagger b_j\nonumber\\
		&+\sum_{\mu j}g_{\mu j}c_\mu^\dagger c_\mu(b_j+b_j^\dagger)
		+\sum_jf_j(b_j+b_j^\dagger)\nonumber\\
		&+i\left[\mathscr E_a(t)a^\dagger+E_ce^{-i\omega_{cp}t}c^\dagger-\hc\right],
	\end{align}
	where $c_a=a$ and $c_c=c$, $\mathscr E_a(t)=E_-e^{-i(\omega_{a0}-\Omega)t}+E_+e^{-i(\omega_{a0}+\Omega)t}$, and $\Omega=(\omega_1+\omega_2)/2$. Here $\omega_{a0}$ is the midpoint of the two main-cavity drive frequencies and $\omega_{cp}$ is the auxiliary drive frequency. The complex amplitudes include the pump phases. For a single-frequency input drive with power $P_s$, frequency $\omega_s$, phase $\phi_s$, and external energy decay rate $\kappa_{\mathrm{ex},s}$, the drive amplitude is $E_s=\sqrt{\kappa_{\mathrm{ex},s}P_s/(\hbar\omega_s)}e^{i\phi_s}$.

	Using the transformation $U=\exp[-it(\omega_{a0}a^\dagger a+\omega_{cp}c^\dagger c)]$ and $H_R=U^\dagger HU-i\hbar U^\dagger\dot U$, we obtain
	\begin{align}
		H_R(t)/\hbar={}&\sum_\mu\Delta_\mu c_\mu^\dagger c_\mu+\sum_j\omega_jb_j^\dagger b_j\nonumber\\
		&+\sum_{\mu j}g_{\mu j}c_\mu^\dagger c_\mu(b_j+b_j^\dagger)
		+\sum_jf_j(b_j+b_j^\dagger)\nonumber\\
		&+i\left[E_a(t)a^\dagger+E_cc^\dagger-\hc\right],
	\end{align}
	where $\Delta_a=\omega_a^{(0)}-\omega_{a0}$, $\Delta_c=\omega_c^{(0)}-\omega_{cp}$, $E_a(t)=E_-e^{i\Omega t}+E_+e^{-i\Omega t}$, and $E_c(t)=E_c$. Detuning is defined as cavity frequency minus drive frequency, so red detuning takes a positive value.

	Each mode is coupled to an independent Markovian thermal bath, and we assume that the bath correlation time is much shorter than the decay times of each cavity mode and mechanical mode. Denoting the energy decay rates of the cavity fields and mechanical modes by $\kappa_\mu$ and $\gamma_j$, respectively, we obtain the Langevin equations
	\begin{align}
		\dot c_\mu={}&-\left[\kappa_\mu/2+i\Delta_\mu+i\sum_jg_{\mu j}(b_j+b_j^\dagger)\right]c_\mu\nonumber\\
		&+E_\mu(t)+\sqrt{\kappa_\mu}\,c_{\mu,\mathrm{in}},\nonumber\\
		\dot b_j={}&-(\gamma_j/2+i\omega_j)b_j-i\left[f_j+\sum_\mu g_{\mu j}c_\mu^\dagger c_\mu\right]\nonumber\\
		&+\sqrt{\gamma_j}\,b_{j,\mathrm{in}}.
	\end{align}
	The mechanical input correlations are $\langle b_{j,\mathrm{in}}^\dagger(t)b_{k,\mathrm{in}}(t')\rangle=n_j\delta_{jk}\delta(t-t')$ and $\langle b_{j,\mathrm{in}}(t)b_{k,\mathrm{in}}^\dagger(t')\rangle=(n_j+1)\delta_{jk}\delta(t-t')$. The cavity input satisfies the corresponding relation with occupation number $N_\mu$. At temperature $T$, $n_j=[e^{\hbar\omega_j/(k_{\mathrm{B}}T)}-1]^{-1}$ and $N_\mu=[e^{\hbar\omega_\mu^{(0)}/(k_{\mathrm{B}}T)}-1]^{-1}$, evaluated at the mechanical and bare cavity frequencies, respectively.

	In the reference periodic state under strong coherent pumping, $|\alpha_\mu|\gg 1$. We separate the mean field and the fluctuations as $c_\mu=\alpha_\mu+d_\mu$ and $b_j=\beta_j+\delta b_j$. The semiclassical mean fields satisfy
	\begin{align}
		\dot\alpha_\mu&=-[\kappa_\mu/2+i\widetilde\Delta_\mu(t)]\alpha_\mu+E_\mu(t),\nonumber\\
		\dot\beta_j&=-(\gamma_j/2+i\omega_j)\beta_j\nonumber\\
		&\quad-i\left[f_j+\sum_\mu g_{\mu j}|\alpha_\mu|^2\right],\nonumber\\
		\widetilde\Delta_\mu(t)&=\Delta_\mu+\sum_jg_{\mu j}(\beta_j+\beta_j^*).
		\label{equ005}
	\end{align}
	The mean quadratures are $\bar q_j=\sqrt{2}\operatorname{Re}\beta_j$ and $\bar p_j=\sqrt{2}\operatorname{Im}\beta_j$. Overbars denote time-dependent mean-field quantities. A period average is written as $\langle X\rangle_{\mathcal T}=\mathcal T^{-1}\int_0^{\mathcal T}X(t)\,\mathrm{d}t$, with $\mathcal T=2\pi/\Omega$. Averaging their equations of motion along the periodic orbit gives
	\begin{align}
		\langle\bar q_j\rangle_{\mathcal T}&=-\frac{\sqrt{2}\omega_j}{\omega_j^2+(\gamma_j/2)^2}
		\left[f_j+\sum_\mu g_{\mu j}\langle|\alpha_\mu|^2\rangle_{\mathcal T}\right],\nonumber\\
		\langle\bar p_j\rangle_{\mathcal T}&=\frac{\gamma_j}{2\omega_j}\langle\bar q_j\rangle_{\mathcal T}.
		\label{equ006}
	\end{align}
	The compensation condition $f_j=-\sum_\mu g_{\mu j}\langle|\alpha_\mu|^2\rangle_{\mathcal T}$ determines the orbit center through Eq.~\eqref{equ006}. The opposite-sign coupling of the auxiliary cavity makes the two compensation coefficients $f_1$ and $f_2$ different. We solve the compensation condition together with the mean-field equations, balancing the period-averaged radiation forces while retaining the oscillating radiation pressure that drives the common motion.

	Here $f_j$ is a force coefficient with dimensions of angular frequency, and $F_{j,\mathrm{dc}}=-\hbar f_j/x_{\mathrm{zpf},j}$ is the force actually applied. For the force and displacement estimates, we use an effective mass $m_1=m_2=70\,\mathrm{pg}=7\times10^{-14}\,\mathrm{kg}$, taking the reported mechanical drumhead masses as a reference scale~\cite{KotlerS2021}. At $9.2\,\mathrm{MHz}$ this gives $x_{\mathrm{zpf},j}\simeq3.61\,\mathrm{fm}$. The compensation coefficients in Table~\ref{tab1} then correspond to forces of approximately $26.4\,\mathrm{pN}$ and $6.59\,\mathrm{pN}$. Applied alone, these forces produce static displacements of approximately $0.113\,\mathrm{pm}$ and $0.0282\,\mathrm{pm}$, respectively. The periodic orbit centers reflect both the static and radiation forces. We use the same calibrated mechanical reference positions for all pump settings. This convention keeps pump-induced shifts of the orbit centers in the mean-error term. Independent shifts of the two coordinate origins change this term, while $S_Q$, entanglement, and steering are invariant under local displacements. The cavity detunings and displacement responses depend on the physical operating point. The Supplemental Material~\cite{SupplementalMaterial} gives the voltage conversion and defines the differential bias drift in Sec.~\suppref{sec:experimental}.

	Keeping the quadratic terms of the fluctuations gives
	\begin{align}
		H_{\mathrm{lin}}(t)/\hbar={}&\sum_\mu\widetilde\Delta_\mu(t)d_\mu^\dagger d_\mu
		+\sum_j\omega_j\delta b_j^\dagger\delta b_j\nonumber\\
		&+\sum_{\mu j}\Bigl[G_{\mu j}(t)d_\mu^\dagger+G_{\mu j}^*(t)d_\mu\Bigr](\delta b_j+\delta b_j^\dagger),
	\end{align}
	where $G_{\mu j}(t)=g_{\mu j}\alpha_\mu(t)$. Introducing $\delta b_{\mathrm{c}}=(\delta b_1+\delta b_2)/\sqrt{2}$, $\delta b_{\mathrm{d}}=(\delta b_1-\delta b_2)/\sqrt{2}$, and $\delta=(\omega_1-\omega_2)/2$, the mechanical free term becomes $\Omega(\delta b_{\mathrm{c}}^\dagger \delta b_{\mathrm{c}}+\delta b_{\mathrm{d}}^\dagger \delta b_{\mathrm{d}})+\delta(\delta b_{\mathrm{c}}^\dagger \delta b_{\mathrm{d}}+\delta b_{\mathrm{d}}^\dagger \delta b_{\mathrm{c}})$. Therefore, frequency mismatch transfers excitation between the common and differential coordinates.

	In the mechanical slow-variable reference frame, $\delta b_{\mathrm{c,s}}=e^{i\Omega t}\delta b_{\mathrm{c}}$ and $\delta b_{\mathrm{d,s}}=e^{i\Omega t}\delta b_{\mathrm{d}}$, with $\delta b_{j,s}=e^{i\Omega t}\delta b_j$. The leading two-harmonic approximation $\alpha_a(t)\simeq\alpha_-e^{i\Omega t}+\alpha_+e^{-i\Omega t}$ defines $G_{\mathrm{c},\pm}=\sqrt{2}g_a\alpha_\pm$ and gives the interaction
	\begin{align}
		H_a(t)/\hbar={}&d_a^\dagger\Bigl[G_{\mathrm{c},-}\delta b_{\mathrm{c,s}}+G_{\mathrm{c},+}\delta b_{\mathrm{c,s}}^\dagger\nonumber\\
		&\quad+G_{\mathrm{c},-}\delta b_{\mathrm{c,s}}^\dagger e^{2i\Omega t}+G_{\mathrm{c},+}\delta b_{\mathrm{c,s}}e^{-2i\Omega t}\Bigr]+\hc
	\end{align}
	The first two terms describe the exchange process of the red pump and the pair-creation process of the blue pump, respectively. The remaining terms oscillate at $2\Omega$ and describe counter-rotating processes. In the numerical calculation, the coupling $G_{aj}(t)=g_{aj}\alpha_a(t)$ uses the periodic cavity field from the self-consistent mean orbit, including its higher harmonics.

	The auxiliary cavity acts on the differential mode with collective coupling $G_{\mathrm{d}}=\sqrt{2}g_c\langle\alpha_c\rangle_{\mathcal T}$, where $\langle\alpha_c\rangle_{\mathcal T}$ is the period average of the auxiliary-cavity mean field. When $\kappa_c/2\gg |G_{\mathrm{d}}|,|\delta|,\gamma_j$, and the auxiliary-cavity envelope varies slowly over its relaxation time, we locally eliminate the auxiliary cavity responses at the positive and negative mechanical sidebands, and average the rapidly oscillating sideband cross terms in the auxiliary channel, obtaining the cooling and heating rates
	\begin{equation}
		\Gamma_\pm=\frac{|G_{\mathrm{d}}|^2\kappa_c}{(\kappa_c/2)^2+(\widetilde\Delta_{c,\mathrm{av}}\pm\Omega)^2},
	\end{equation}
	where $\Gamma_-$ is the anti-Stokes cooling rate and $\Gamma_+$ is the Stokes heating rate. The effective reservoir uses constant coefficients. At the reference point, $|G_{\mathrm{d}}|^2$ and $\widetilde\Delta_{c,\mathrm{av}}$ take their nominal values, with $\widetilde\Delta_{c,\mathrm{av}}=\Omega$. For parameter sweeps, they are set by the period averages $2g_c^2\langle|\alpha_c|^2\rangle_{\mathcal T}$ and $\langle\widetilde\Delta_c\rangle_{\mathcal T}$, respectively. The auxiliary cavity also shifts the differential-mode frequency by
	\begin{equation}
		\delta\Omega_{\mathrm{d}}=-|G_{\mathrm{d}}|^2\sum_{\sigma=\pm1}
		\frac{\widetilde\Delta_{c,\mathrm{av}}+\sigma\Omega}{(\kappa_c/2)^2+(\widetilde\Delta_{c,\mathrm{av}}+\sigma\Omega)^2}.
	\end{equation}
	The corresponding downward and upward transition coefficients are $C_\downarrow=(N_c+1)\Gamma_-+N_c\Gamma_+$ and $C_\uparrow=N_c\Gamma_-+(N_c+1)\Gamma_+$, and the net damping is $\Gamma=C_\downarrow-C_\uparrow=\Gamma_--\Gamma_+$.

	The effective three-mode fluctuation Hamiltonian uses the main-cavity interaction $H_a(t)$ constructed from the full periodic field $\alpha_a(t)$. It is
	\begin{align}
		H_3(t)/\hbar={}&\widetilde\Delta_a(t)d_a^\dagger d_a+H_a(t)/\hbar\nonumber\\
		&+\delta\bigl(\delta b_{\mathrm{c,s}}^\dagger \delta b_{\mathrm{d,s}}+\delta b_{\mathrm{d,s}}^\dagger \delta b_{\mathrm{c,s}}\bigr)\nonumber\\
		&+\delta\Omega_{\mathrm{d}}\delta b_{\mathrm{d,s}}^\dagger \delta b_{\mathrm{d,s}}.
	\end{align}
	Define $\mathcal{D}[o]\rho=o\rho o^\dagger-\{o^\dagger o,\rho\}/2$. The corresponding master equation is
	\begin{align}
		\dot\rho_3={}&-i[H_3(t)/\hbar,\rho_3]\nonumber\\
		&+\kappa_a\bigl[(N_a+1)\mathcal{D}[d_a]+N_a\mathcal{D}[d_a^\dagger]\bigr]\rho_3\nonumber\\
		&+\sum_j\gamma_j\bigl[(n_j+1)\mathcal{D}[\delta b_{j,s}]+n_j\mathcal{D}[\delta b_{j,s}^\dagger]\bigr]\rho_3\nonumber\\
		&+\bigl(C_\downarrow\mathcal{D}[\delta b_{\mathrm{d,s}}]+C_\uparrow\mathcal{D}[\delta b_{\mathrm{d,s}}^\dagger]\bigr)\rho_3.
		\label{equ012}
	\end{align}
	The auxiliary-cavity mean field determines the radiation pressure and the working-point calibration, while its eliminated fluctuations provide the differential-mode damping, frequency shift, and diffusion in Eq.~\eqref{equ012}. This separation retains the periodic interaction of the main cavity and gives the three-mode Gaussian evolution near the mean orbit.

	Returning the mechanical quadratures to their original frame while keeping the main cavity in its rotating frame, we calculate the periodic dynamics in the basis $u=(X_a,Y_a,\delta q_1,\delta p_1,\delta q_2,\delta p_2)^T$, where $X_a=(d_a+d_a^\dagger)/\sqrt{2}$ and $Y_a=(d_a-d_a^\dagger)/(i\sqrt{2})$; the mechanical quadratures use the same normalization, and the vacuum covariance is $I_2/2$. The drift matrix of the main cavity and mechanical modes is
	\begin{equation}
		A_0(t)=\begin{pmatrix}C_a&K_1&K_2\\L_1&M_1&0\\L_2&0&M_2\end{pmatrix},
	\end{equation}
	where $C_a=\smat{-\kappa_a/2&\widetilde\Delta_a\\-\widetilde\Delta_a&-\kappa_a/2}$ and $M_j=\smat{-\gamma_j/2&\omega_j\\-\omega_j&-\gamma_j/2}$, and
	\begin{align}
		K_j&=\begin{pmatrix}2\operatorname{Im}G_{aj}&0\\-2\operatorname{Re}G_{aj}&0\end{pmatrix},\nonumber\\
		L_j&=\begin{pmatrix}0&0\\-2\operatorname{Re}G_{aj}&-2\operatorname{Im}G_{aj}\end{pmatrix}.
	\end{align}
	Define the differential-mode projection $T_{\mathrm{d}}=\frac{1}{\sqrt{2}}\smat{1&0&-1&0\\0&1&0&-1}$, $P_{\mathrm{d}}=T_{\mathrm{d}}^TT_{\mathrm{d}}$, $J_m=\operatorname{diag}(J_2,J_2)$, and $J_2=\smat{0&1\\-1&0}$. The effective drift and diffusion matrices are
	\begin{align}
		A_3(t)&=A_0(t)+\operatorname{diag}\bigl[0_2,-\tfrac{\Gamma}{2}P_{\mathrm{d}}+\delta\Omega_{\mathrm{d}}J_mP_{\mathrm{d}}\bigr],\nonumber\\
		\mathsf D_3&=\mathsf D_0+\operatorname{diag}\bigl[0_2,\tfrac{C_\downarrow+C_\uparrow}{2}P_{\mathrm{d}}\bigr],
		\label{equ015}
	\end{align}
	where $0_2$ and $I_2$ are the $2\times2$ zero and identity matrices, respectively, and
	\begin{equation*}
		\mathsf D_0=\operatorname{diag}\bigl[\kappa_a(N_a+\tfrac{1}{2})I_2,
		\gamma_1(n_1+\tfrac{1}{2})I_2,\gamma_2(n_2+\tfrac{1}{2})I_2\bigr].
	\end{equation*}
	Differential-mode damping is accompanied by auxiliary-cavity noise, which produces cross diffusion in the local mechanical basis. For the zero-mean fluctuation quadratures $u_i$, the covariance $V$ has entries $V_{ij}=\langle u_i u_j+u_j u_i\rangle/2$ and satisfies
	\begin{equation}
		\dot V=A_3(t)V+VA_3^T(t)+\mathsf D_3.
	\end{equation}
	For coefficients with period $\mathcal T$, the propagator satisfies $\partial_t\Phi(t,s)=A_3(t)\Phi(t,s)$ with $\Phi(s,s)=I_6$. The one-period evolution matrix is $M=\Phi(\mathcal T,0)$. Here we use $\mathcal T=2\pi/\Omega$, which is twice the intensity beat period of the two-tone pump. Stability requires the spectral radius $\rho(M)<1$, and the periodic covariance satisfies
	\begin{align}
		V_*(0)&=MV_*(0)M^T+Q_{\mathcal T},\nonumber\\
		Q_{\mathcal T}&=\int_0^{\mathcal T}\Phi(\mathcal T,s)\mathsf D_3\Phi^T(\mathcal T,s)\,\dd s.
	\end{align}
	Advancing this initial covariance by one period gives $V_*(t)$. Supplemental Material Fig.~\suppref{fig8} reports the checks of integration, harmonic truncation, and quantum physicality. The Floquet--Lyapunov construction~\cite{PietikainenNJP2020c} retains the periodic drift and gives the fluctuations of the synchronized state over the whole drive period.

	\begin{figure*}[t]
		\centering\includegraphics[width=.94\textwidth,height=.38\textheight,keepaspectratio]{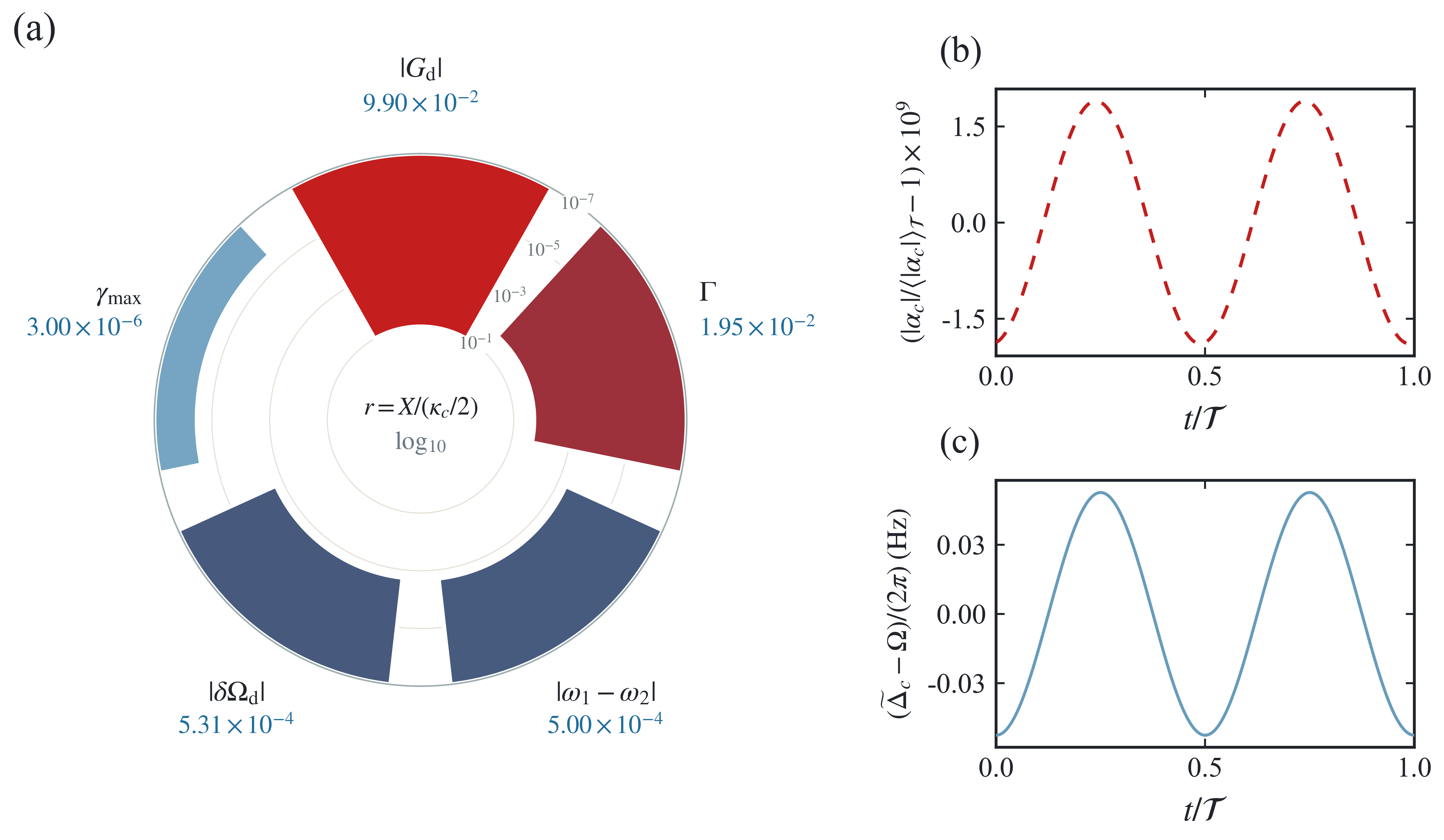}
		\caption{Conditions for eliminating the auxiliary cavity. (a) Collective coupling, net damping, full mechanical frequency difference, magnitude of the induced frequency shift, and the larger intrinsic mechanical energy decay rate $\gamma_{\max}=\max(\gamma_1,\gamma_2)$, all normalized to the auxiliary-cavity amplitude decay rate $\kappa_c/2$. (b) Relative variation of the auxiliary-cavity mean amplitude about its period average, multiplied by $10^9$. (c) Deviation of the effective auxiliary-cavity detuning from the red sideband, $(\widetilde\Delta_c-\Omega)/(2\pi)$, in hertz.}
		\label{fig2}
	\end{figure*}

	The response kernel of the auxiliary cavity is $e^{-(\kappa_c/2+i\Delta_s)\tau}$, where $\Delta_s=\widetilde\Delta_{c,\mathrm{av}}-\Omega$, so the memory time is $2/\kappa_c\simeq 0.159\,\mu\mathrm{s}$. To check whether the auxiliary cavity can relax before the mechanical slow envelope changes, Fig.~\ref{fig2}(a) divides the collective coupling, induced net damping, full frequency difference, magnitude of the induced frequency shift, and the larger intrinsic mechanical energy decay rate $\gamma_{\max}=\max(\gamma_1,\gamma_2)$ by $\kappa_c/2$. The largest scale ratio is $|G_{\mathrm{d}}|/(\kappa_c/2)\simeq 0.099$, and $\Gamma/(\kappa_c/2)\simeq 0.0195$. In the mechanical slow frame, the auxiliary channel keeps two sideband responses, and the local approximation depends on how the slow envelope changes within the memory time. The $2\Omega$ counter-rotating terms of the main cavity are kept in the periodic calculation, with $\max_\pm|G_{\mathrm{c},\pm}|/(2\Omega)\simeq 5.37\times 10^{-3}$. When the auxiliary cavity is kept explicitly on the same mean orbit, the maximum difference in $S_C$ between the two solutions at the same phase within the period is about $2.1\times 10^{-4}$, and the corresponding differences in logarithmic negativity and both steering measures are below $1.6\times 10^{-4}$. Within the same period, the relative deviation of the auxiliary-cavity amplitude and the detuning modulation shown in Fig.~\ref{fig2}(b,c) are within about $\pm2\times 10^{-9}$ and $\pm0.053\,\mathrm{Hz}$, respectively. Thus, approximately constant auxiliary drift and diffusion can be used on the reference periodic orbit, while the Stokes heating and frequency shift from finite sideband resolution are retained~\cite{cernotikPRA2015}. The choice of auxiliary linewidth and pump is shown in Supplemental Material Fig.~\suppref{fig10}.

	\section{Measures of Synchronization and Quantum Correlations}
	\label{sec:measures}
	We identify common forced oscillation by the finite amplitude and phase alignment of the mean orbits and quantify the residual relative-phase noise. Following the continuous-variable measures of Mari et al.~\cite{MariPRL2013a}, we use $S_C$ to quantify relative motion about the calibrated origins. Both an aligned periodic orbit and a cooled stationary state can have a large $S_C$ because both can have small relative second moments. The common periodic drive sets the oscillation frequency in this system. The relative coordinates $q_-=(q_1-q_2)/\sqrt{2}$ and $p_-=(p_1-p_2)/\sqrt{2}$ are used to quantify mechanical synchronization. Full synchronization includes both the relative mean motion and the fluctuations, while fluctuation synchronization depends only on the covariance:
	\begin{equation}
		S_C=\frac{1}{\varepsilon_m+\Tr V_{\mathrm{d}}},\qquad S_Q=\frac{1}{\Tr V_{\mathrm{d}}},
		\label{equ018}
	\end{equation}
	where $\varepsilon_m=\bar q_-^2+\bar p_-^2$ is the mean-motion contribution, and $V_{\mathrm{d}}=T_{\mathrm{d}}V_mT_{\mathrm{d}}^T$ is the differential-mode covariance, with $V_m$ the mechanical subblock of $V$. Let $n_{\mathrm{d}}^{\mathrm{fl}}=(\Tr V_{\mathrm{d}}-1)/2$; the full synchronization measure can be written as $S_C=[1+\varepsilon_m+2n_{\mathrm{d}}^{\mathrm{fl}}]^{-1}$. The uncertainty relation gives $S_C\le S_Q\le 1$. Reaching $S_C=1$ requires zero relative mean motion and vacuum covariance of the differential-mode fluctuations. The total second moment of the relative quadratures is $S_C^{-1}=\langle q_-^2+p_-^2\rangle$. Its excess above the vacuum value is $S_C^{-1}-1=\varepsilon_m+2n_{\mathrm{d}}^{\mathrm{fl}}$.

	Write the mechanical covariance as $V_m=\smat{V_1&C\\C^T&V_2}$. The logarithmic negativity is $E_N=\max\{0,-\ln(2\widetilde\nu_-)\}$, where $\widetilde\nu_-$ is the minimum symplectic eigenvalue of the partially transposed covariance. The Gaussian steering measures for the two directions are
	\begin{align}
		\mathcal G_{1\to2}&=\max\{0,-\ln[2\sqrt{\det(V_2-C^TV_1^{-1}C)}]\},\nonumber\\
		\mathcal G_{2\to1}&=\max\{0,-\ln[2\sqrt{\det(V_1-CV_2^{-1}C^T)}]\}.
		\label{equ019}
	\end{align}
	Equation~\eqref{equ019} uses the Gaussian steering measure of Ref.~\cite{KogiasPRL2015b}. In either direction, steering is positive when the determinant of the corresponding conditional covariance is below $1/4$ in the chosen quadrature normalization. The correlation measures use natural logarithms.

	\section{Forced Common Motion and Synchronization Error}
	\label{sec:results}
	\begin{table*}[t]
		\caption{Reference parameters based on experimental electromechanical coupling and mechanical coherence. Linewidths use the energy-decay convention. Extra digits kept in the mechanical frequencies are used to resolve the $500\,\mathrm{Hz}$ mismatch. $G_\pm=g_a\alpha_\pm$ is the single-oscillator enhanced coupling, and $G_{\mathrm{c},\pm}=\sqrt{2}G_\pm$ is the collective enhanced coupling; the two differ by $\sqrt{2}$. The force and displacement conversions use $m_j=70\,\mathrm{pg}$ and $x_{\mathrm{zpf},j}\simeq3.61\,\mathrm{fm}$.}
		\label{tab1}
		\small\setlength{\tabcolsep}{3pt}
		\begin{ruledtabular}
			\begin{tabular}{@{}ll@{\hspace{2em}}ll@{}}
				Parameter & Value & Parameter & Value\\\hline
				$T$ & $20\,\mathrm{mK}$ & $x_{j,\mathrm{dc}}=F_{j,\mathrm{dc}}/(m_j\omega_j^2)$ & $0.113,\,0.0282\,\mathrm{pm}$\\
				$\omega_{1,2}/(2\pi)$ & $9.19975,\,9.20025\,\mathrm{MHz}$ & $|G_-|/(2\pi),\,|G_+|/(2\pi)$ & $69.817,\,57.38\,\mathrm{kHz}$\\
				$\gamma_{1,2}/(2\pi)$ & $3,\,1\,\mathrm{Hz}$ & $g_c|\langle\alpha_c\rangle_{\mathcal T}|/(2\pi)$ (single oscillator) & $70\,\mathrm{kHz}$\\
				$Q_{1,2}=\omega_{1,2}/\gamma_{1,2}$ & $3.067\times 10^6,\,9.2\times 10^6$ & $\omega_{a0}/(2\pi),\,\omega_c^{(0)}/(2\pi)$ & $4.2,\,5.2\,\mathrm{GHz}$\\
				$g_{a,c}/(2\pi)$ & $91,\,91\,\mathrm{Hz}$ & $\Delta_a/(2\pi),\,\Delta_c/(2\pi)$ & $0,\,9.2\,\mathrm{MHz}$\\
				$\kappa_{a,c}/(2\pi)$ & $0.678,\,2\,\mathrm{MHz}$ & $\kappa_{\mathrm{ex},-},\,\kappa_{\mathrm{ex},+},\,\kappa_{\mathrm{ex},c}$ & $\eta_-\kappa_a,\,\eta_+\kappa_a,\,\eta_c\kappa_c$\\
				$f_1/(2\pi),\,f_2/(2\pi)$ & $-143.592,\,-35.9\,\mathrm{MHz}$ & $\eta_-P_-,\,\eta_+P_+,\,\eta_cP_c$ & $1.284,\,0.871,\,0.548\,\mathrm{nW}$\\
				$F_{1,\mathrm{dc}},F_{2,\mathrm{dc}}$ ($m_j=70\,\mathrm{pg}$) & $26.4,\,6.59\,\mathrm{pN}$ & $P_+/P_-$ (same port with $\eta_+=\eta_-$) & $0.678$\\
			\end{tabular}
		\end{ruledtabular}
	\end{table*}

	The two mechanical modes are nearly degenerate, with a mean frequency of $9.2\,\mathrm{MHz}$, an absolute frequency difference $\Delta\omega/(2\pi)=500\,\mathrm{Hz}$ where $\Delta\omega=|\omega_1-\omega_2|=2|\delta|$, and a damping ratio $\gamma_1/\gamma_2=3$. Table~\ref{tab1} lists the reference parameters. The single-photon coupling of $91\,\mathrm{Hz}$ (in frequency units) is based on a measured vacuum coupling in a microwave electromechanical device~\cite{BernierNC2017}. The mechanical quality factors are of the order achieved in high-coherence electromechanical devices~\cite{DieterlePRApplied2016}. The main-cavity carrier is tuned to the reference resonance, and the auxiliary pump is placed on the reference red sideband. With the period-averaged displacement of each oscillator set to zero, the averaged effective detunings equal the bare detunings listed in the table. The initial cavity-field estimates are $\alpha_\pm=E_\pm/(\kappa_a/2\mp i\Omega)$ and $\langle\alpha_c\rangle_{\mathcal T}=E_c/(\kappa_c/2+i\Omega)$. The initial DC force is estimated from Eq.~\eqref{equ006} using the sum of the mean photon numbers of the two main-cavity harmonics and the mean photon number of the auxiliary cavity. The compensation coefficients are then updated using the self-consistent periodic solution. The main-cavity collective couplings are $G_{\mathrm{c},\pm}=\sqrt{2}G_\pm$, and the auxiliary-cavity collective coupling is $|G_{\mathrm{d}}|/(2\pi)\simeq 98.995\,\mathrm{kHz}$; the cooling rate, heating rate, and frequency shift divided by $2\pi$ are about $19.6\,\mathrm{kHz}$, $57.722\,\mathrm{Hz}$, and $-531.04\,\mathrm{Hz}$, respectively. The frequency shift is comparable to the mechanical frequency difference and is therefore included in the periodic drift. The incident power is converted by $|E_s|^2=\kappa_{\mathrm{ex},s}P_s/(\hbar\omega_s)$; the table lists the products $\eta_s P_s$, with $\eta_s$ the fraction of the total cavity linewidth due to external coupling. Port calibration determines the incident powers. The comparisons of the three-mode periodic state are summarized in Table~\ref{tab:controls}. The controls separate the effects of auxiliary cooling and main-cavity squeezing at fixed or rebalanced DC force.

	\begin{table*}[t]
		\centering\small
		\caption{Control conditions and periodic observables. Synchronization,
			entanglement, and steering take their respective periodic minima, while
			the differential-mode occupation and mean error take periodic maxima.
			The extrema are taken independently for each observable. All rows use the same
			effective three-mode description, and the row with the blue pump off uses
			the reference DC force.}
		\label{tab:controls}
		\setlength{\tabcolsep}{5pt}
		\begin{ruledtabular}
			\begin{tabular}{lrrrrrr}
				Condition & $S_{C,\min}$ & $n_{\mathrm{d},\max}^{\mathrm{fl}}$
				& $\max\varepsilon_m$ & $E_{N,\min}$
				& $\mathcal G_{1\to2,\min}$ & $\mathcal G_{2\to1,\min}$\\
				\hline
				All pumps, rebalanced
				& $0.984$ & $0.00825$ & $8.35\times 10^{-8}$ & $1.093$ & $0.504$ & $0.493$\\
				Auxiliary pump off, rebalanced
				& $0.0614$ & $7.64$ & $8.35\times 10^{-8}$ & $0$ & $0$ & $0$\\
				Blue pump off, fixed DC
				& $0.985$ & $0.00754$ & $4.58\times 10^{-8}$ & $0$ & $0$ & $0$\\
				Auxiliary pump off, fixed DC
				& $0.00652$ & $7.64$ & $137$ & $0$ & $0$ & $0$\\
			\end{tabular}
		\end{ruledtabular}
	\end{table*}

	\begin{figure*}[t]
		\centering\includegraphics[width=.94\textwidth,height=.38\textheight,keepaspectratio]{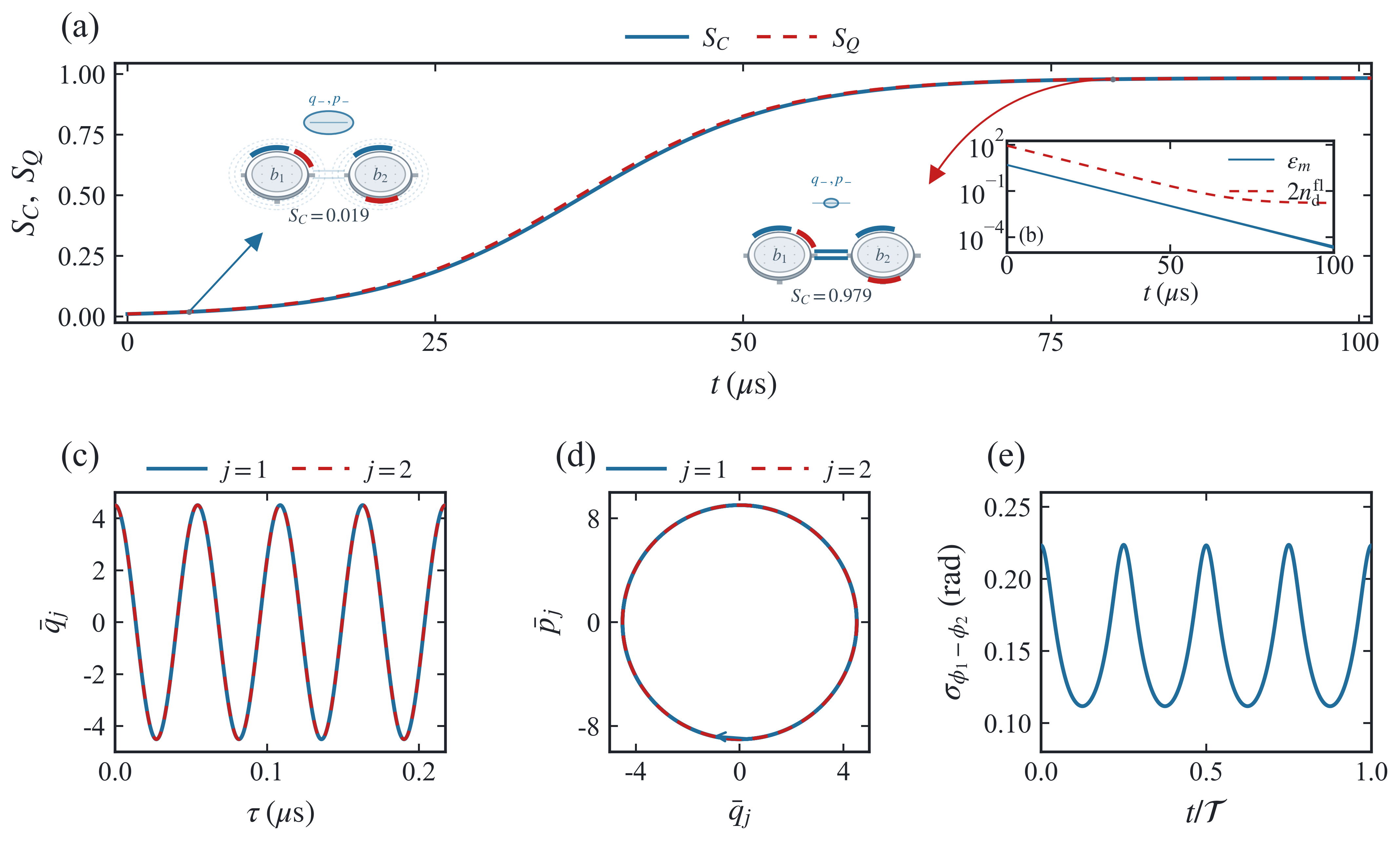}
		\caption{Synchronization on a periodic pump background. (a) Full synchronization $S_C$ and fluctuation synchronization $S_Q$ during relaxation of the initial differential-mode displacement. (b) Inset of (a): decomposition of the mean error and the differential-mode fluctuation error. (c) Mean positions over two drive periods in the periodic state. Here $\tau$ is measured from the start of the time window, and solid and dashed lines denote oscillators 1 and 2, respectively. (d) Mean phase-space orbits of the dimensionless quadratures $(\bar q_j,\bar p_j)$. (e) Standard deviation of the linearized relative phase-space angle in the reference periodic state. For the relaxation in (a,b), the mechanical fluctuations start in independent thermal states, and the differential-mode mean offsets are $\bar q_-=2$, $\bar p_-=-1$.}
		\label{fig3}
	\end{figure*}

	On the pre-established periodic pump background, we apply mean differential-mode offsets $\bar q_-=2$, $\bar p_-=-1$ to the mechanical system and start from independent $20\,\mathrm{mK}$ mechanical thermal fluctuations. In Fig.~\ref{fig3}(a), the differential-mode noise and the relative mean motion decay gradually, and $S_C$ rises from about $0.01$ to a periodic plateau. Figure~\ref{fig3}(b) decomposes the error according to Eq.~\eqref{equ018}, where $\varepsilon_m=S_C^{-1}-S_Q^{-1}$ and $2n_{\mathrm{d}}^{\mathrm{fl}}=S_Q^{-1}-1$. In the reference periodic state, setting the residual mean error to zero changes $S_{C,\min}$ by only about $8.1\times 10^{-8}$, so the synchronization measure at this working point is determined by the residual differential-mode noise~\cite{MariPRL2013a}. The mechanical mean motion is driven by the $2\Omega$ beat of the main-cavity intensity. Substituting the two-tone couplings of Table~\ref{tab1}, the analytical response at $2\Omega/(2\pi)=18.4\,\mathrm{MHz}$ gives a dimensionless position amplitude of about $4.51$, consistent with the Floquet numerical solution in Fig.~\ref{fig3}(c). The nearly overlapping orbits in Fig.~\ref{fig3}(d) correspond to this off-resonant common forced motion. Within the period, the mean orbit angles $\bar\phi_j=\arg(\bar q_j+i\bar p_j)$ of the two oscillators differ by at most about $2.7\times 10^{-5}\,\mathrm{rad}$, while the standard deviation of the relative orbit-angle fluctuation in Fig.~\ref{fig3}(e) is about $0.11$--$0.22\,\mathrm{rad}$. These two observables characterize mean phase alignment and phase noise, respectively. The phase-variance estimator is given in Supplemental Material Sec.~\suppref{sec:phase-startup}. Supplemental Material Fig.~\suppref{fig11} shows the relaxation for different initial phases and occupations and the response to damping asymmetry at fixed total damping.

	\begin{figure*}[t]
		\centering\includegraphics[width=.94\textwidth,height=.36\textheight,keepaspectratio]{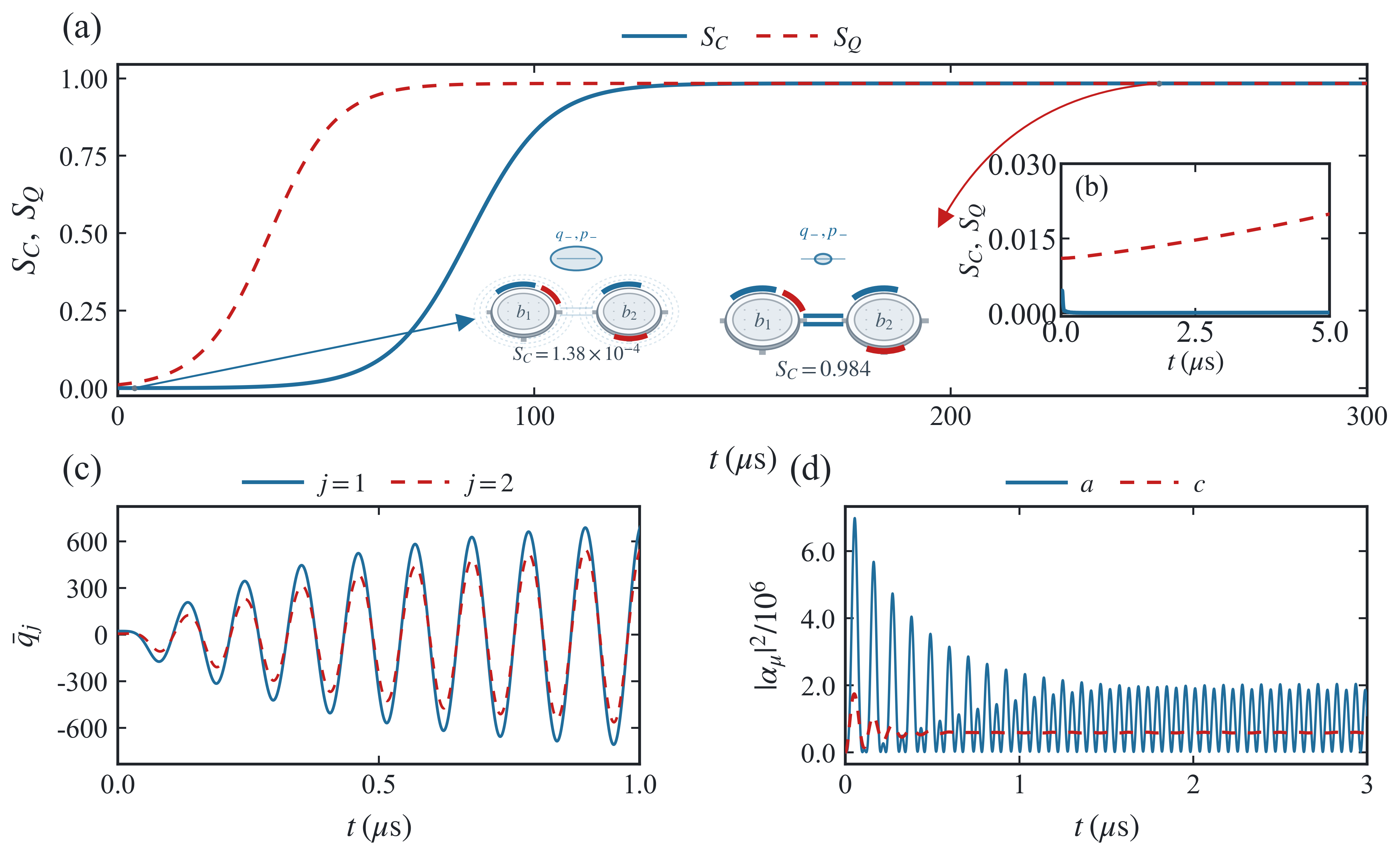}
		\caption{Sudden turn-on of the cavity pumps. (a) Full process of synchronization buildup. (b) Inset of (a), showing the synchronization in the first $5\,\mu\mathrm{s}$. (c) Mechanical mean positions in the first $1\,\mu\mathrm{s}$. (d) Coherent photon numbers in the two cavities during the first $3\,\mu\mathrm{s}$. DC compensation is applied in advance, and the auxiliary cavity dynamics is explicitly retained during startup.}
		\label{fig4}
	\end{figure*}

	During startup, the preset DC forces and the radiation pressure generated by the growing cavity fields act on the same oscillators. In the calculation shown in Fig.~\ref{fig4}, the mechanical oscillators start in independent thermal states centered at their DC equilibrium positions, and both cavities start in vacuum. All three pumps turn on at $t=0$. Their phases are chosen so that the bare-cavity reference amplitudes $\alpha_-$, $\alpha_+$, and $\langle\alpha_c\rangle_{\mathcal T}$ are real and positive at this time origin. Equation~\eqref{equ005} propagates the nonlinear mean fields, and the full four-mode equations propagate the fluctuations. Figure~\ref{fig4}(a) shows that $S_Q$ first approaches a plateau, while $S_C$ undergoes a longer recovery process. The inset (b) expands the first $5\,\mu\mathrm{s}$, during which $S_C$ briefly falls below its initial value of approximately $0.0044$ while $S_Q$ begins to rise. The separation of the two curves shows that when the differential-mode noise decreases, the relative mean motion can still dominate the error. This transient comes from the interference between the homogeneous term decaying as $e^{-\kappa_a t/2}$ in the main-cavity field and the driven cavity field. The coherent photon number therefore develops an $\Omega$ component close to the mechanical eigenfrequency, which excites the relatively large mean displacement in Fig.~\ref{fig4}(c); the pre-established periodic field mainly provides the $2\Omega$ beat and thus does not have the same near-resonant buildup. In Fig.~\ref{fig4}(d), the main-cavity coherent photon number peaks at about $6.99\times 10^6$. The cavity field and the mechanical mean motion then settle toward their periodic values, reducing the total relative error, and the final $S_{C,\min}$ is about $0.984$. Within the first $1\,\mu\mathrm{s}$, the dimensionless mean positions reach approximately $708$ and $564$, while the position standard deviations remain at or below $6.731$. Summing the contributions of the two oscillators, the peak shift of the mean main-cavity frequency is about $0.164\,\mathrm{MHz}$, which is already retained by the nonlinear mean equations, and the peak root-mean-square cavity frequency fluctuation is about $1.225\,\mathrm{kHz}$, about $0.004$ of the main-cavity amplitude decay rate $\kappa_a/2$. We propagate the startup covariance by linearizing the fluctuations along this nonlinear mean trajectory. The fixed-detuning comparison in Supplemental Material Sec.~\suppref{sec:phase-startup} supports this interference mechanism, and Fig.~\suppref{fig12}(a) shows the startup error decomposition. Tailoring the transient drive can accelerate synchronization~\cite{ImpensSR2023}, which motivates testing how the pump envelope affects the preparation time in this system.

	\begin{figure*}[t]
		\centering\includegraphics[width=.94\textwidth,height=.36\textheight,keepaspectratio]{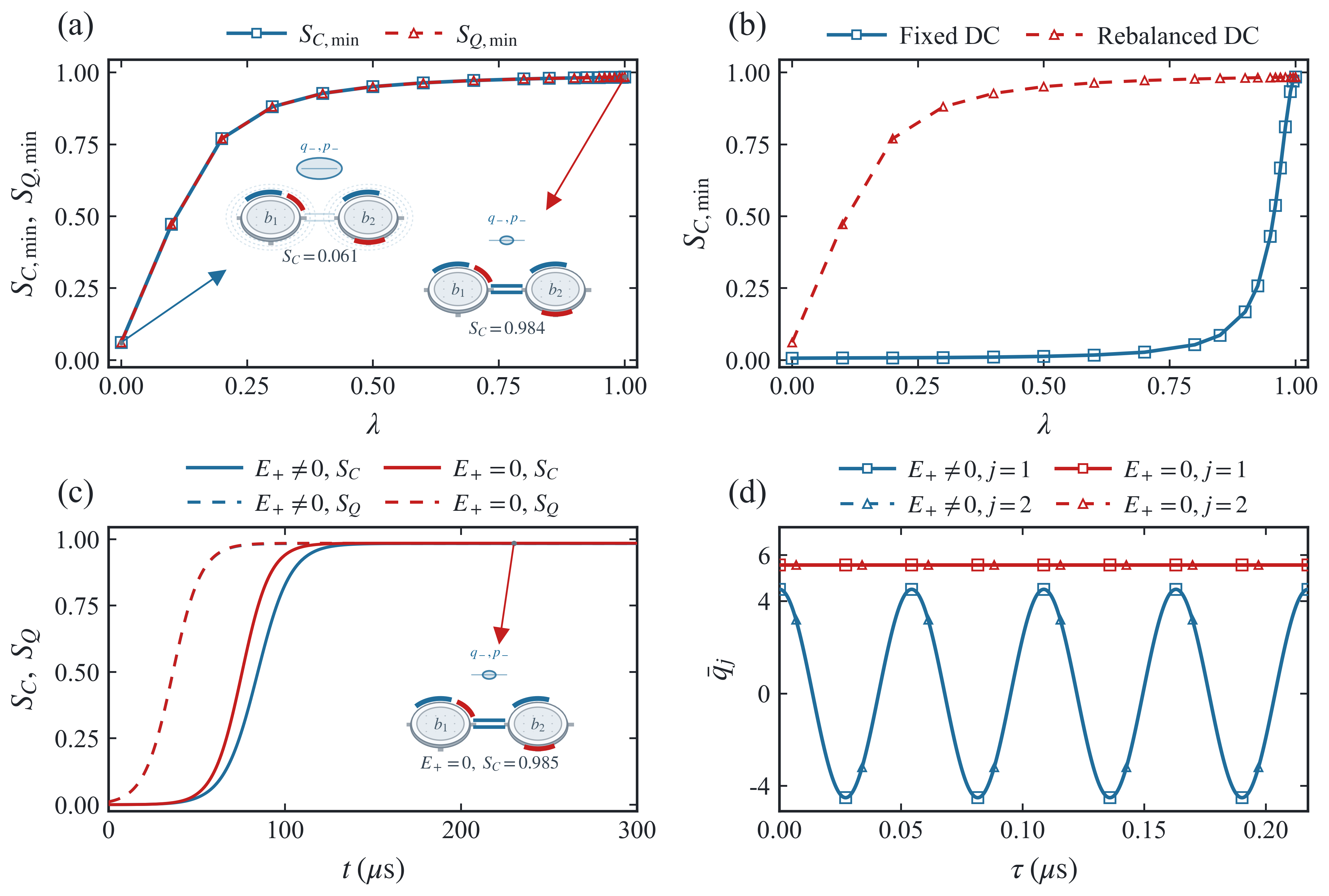}
		\caption{Control of synchronization by the auxiliary pump, static compensation, and the main-cavity blue pump. (a) After rebalancing DC compensation, periodic minima of $S_C$ and $S_Q$ versus the auxiliary drive scaling $E_c\mapsto\lambda E_c$. Here $\lambda=1$ gives the reference pump and $\lambda=0$ turns the auxiliary pump off. The oscillator icons schematically illustrate the indicated values of $S_C$. (b) Full synchronization with fixed and rebalanced DC compensation. (c) Startup evolution of $S_C,S_Q$ when the main cavity uses two-tone pumping and red-only pumping. (d) Final mechanical mean positions under the same pump conditions. The DC forces are fixed at their reference values in (c,d), where blue and red denote $E_+\ne0$ and $E_+=0$, respectively; in (d), solid and dashed lines distinguish the two oscillators.}
		\label{fig5}
	\end{figure*}

	The auxiliary pump changes both the differential-mode dissipation and the mean radiation force. In Fig.~\ref{fig5}(a), DC compensation is rebalanced at each point. As the auxiliary pump increases from zero to its reference amplitude, $S_{C,\min}$ rises from $0.061$ to $0.984$. Figure~\ref{fig5}(b) compares the two compensation settings under the same pump. At $\lambda=0$, fixed reference compensation gives $S_{C,\min}=0.00652$; at $\lambda=0.99$, the $S_{C,\min}$ values with fixed and rebalanced compensation are about $0.934$ and $0.984$, respectively, and both $S_{Q,\min}$ values are about $0.984$. This comparison shows that mean-force mismatch can also limit the full synchronization of the periodic state. Rebalancing isolates the effect of red-sideband cooling on the differential-mode noise, applying the same dissipative mechanism used for near-ground-state cooling of a single oscillator~\cite{TeufelN2011a}. With the auxiliary pump off, the rebalanced differential mode has an occupation of about $7.64$, giving $S_{Q,\min}\simeq 0.0614$. After the main-cavity blue pump is turned off, the two-tone intensity beat disappears, and the mean orbits in Fig.~\ref{fig5}(c,d) with the reference DC force tend to a stationary position of about $5.564$, so the common forced oscillation ends. The auxiliary red pump still transfers differential-mode excitation to the lossy auxiliary cavity, so differential-mode cooling remains; in the three-mode comparison of Table~\ref{tab:controls}, $n_{\mathrm{d},\max}^{\mathrm{fl}}$ decreases from about $0.00825$ to $0.00754$, while $\max\varepsilon_m$ is still on the order of $10^{-8}$. Therefore, $S_C$ and $S_Q$ are almost equal and slightly higher than those of the reference two-tone state, which reflects the close mean positions and the low differential-mode noise. Turning off the blue pump also removes the pair-production process of the common mode, so the two-tone squeezing resource disappears, and the logarithmic negativity and both steering measures vanish. For red-only pumping, the four-mode startup calculation and the effective three-mode calculation both give $S_C$ near $0.985$ in the stationary state. The maximum relative errors $\max_t(S_C^{-1}-1)$ are $0.0165$ for the reference two-tone state and $0.0151$ for the red-only state.

	\begin{figure*}[t]
		\centering\includegraphics[width=.94\textwidth,height=.36\textheight,keepaspectratio]{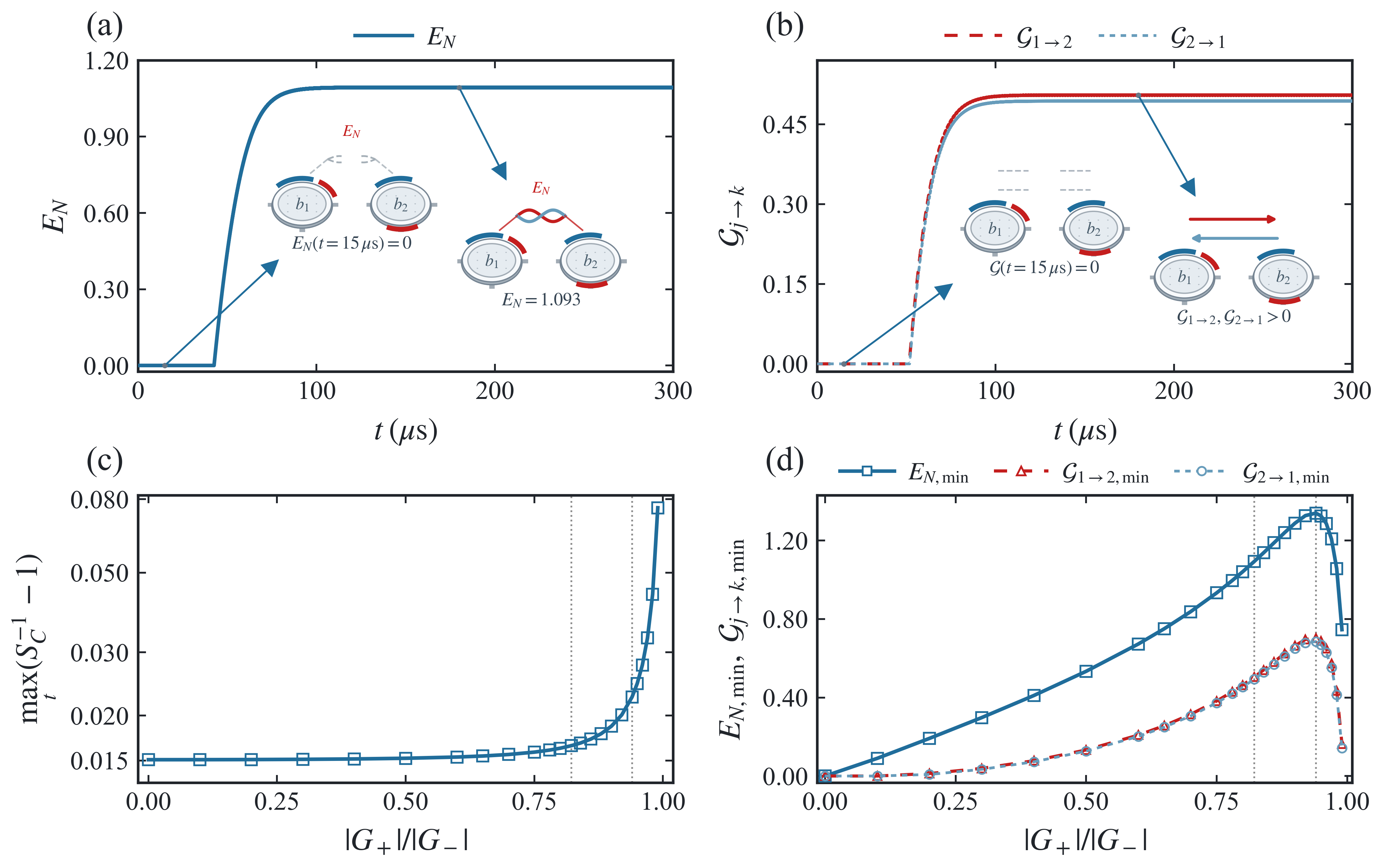}
		\caption{Quantum correlations during startup and pump tuning. (a,b) Entanglement and two-way Gaussian steering after sudden pump turn-on. The startup calculation retains the dynamics of the auxiliary cavity. (c) Maximum relative error $\max_t(S_C^{-1}-1)$ and (d) minimum quantum-correlation measures over a period versus the blue-to-red enhanced coupling ratio $|G_+|/|G_-|$. The vertical axis in (c) uses a logarithmic scale. The two vertical dashed lines mark the reference ratio $0.822$ and the sampled ratio $0.94$ at which the three correlation minima are largest. The red pump and auxiliary pump remain unchanged, DC compensation is rebalanced, and the other parameters are given in Table~\ref{tab1}. The steering directions correspond to the two mechanical modes.}
		\label{fig6}
	\end{figure*}

	Whether the common forced periodic state can maintain quantum correlations depends on how the mechanical covariance changes with pump buildup and tuning. Figure~\ref{fig6}(a,b) shows that entanglement appears before two-way steering during startup from vacuum cavity fields. Entanglement is determined by the minimum symplectic eigenvalue after partial transposition; Gaussian steering requires the determinant of the conditional covariance of the steered mode to fall below the vacuum value, and the difference between the two local covariances makes the steering strength depend on the inference direction~\cite{KogiasPRL2015b}. In the final period, the minima of the logarithmic negativity and the steering measures for the two directions in the three-mode reference state are $1.093$, $0.504$, and $0.493$, respectively. The four-mode result also gives positive minima for all three measures. Cavity dissipation can prepare squeezing by cooling a Bogoliubov mode, and steady-state entanglement of two oscillators has also been observed in electromechanical systems~\cite{KronwaldPRA2013a,Ockeloen-korppiN2018a}. Here, the two-tone main cavity prepares common-mode squeezing, the auxiliary reservoir directly reduces differential-mode noise, and the fluctuations of the two collective modes together determine the local mechanical correlations through the basis transformation~\cite{WoolleyPRA2014a}. To distinguish these effects, Fig.~\ref{fig6}(c,d) fixes the red pump and the auxiliary pump and rebalances the DC force for each blue-to-red ratio. When the blue-to-red ratio increases from $0.822$ to $0.94$, the enhanced common-mode squeezing raises the periodic minimum logarithmic negativity to $1.34$, an increase of about $23\%$, while the maximum differential-mode occupation over a period increases from $0.00825$ to $0.0113$, an increase of about $37\%$. Over the same change in pump ratio, the stronger entanglement thus accompanies increased relative noise as quantified by the differential-mode contribution to the synchronization measure~\cite{MariPRL2013a}. When the blue-to-red ratio continues to increase to $0.99$, the exchange coupling between the Bogoliubov mode and the main cavity weakens, the Floquet stability margin shrinks, and the relaxation becomes slower. The periodic state is still stable at this point, and the minima of the logarithmic negativity and the steering measures for the two directions decrease to $0.746$, $0.164$, and $0.143$, respectively. At the reference point, the smaller eigenvalue $v_{\mathrm{c},-}(t)$ of the common-mode covariance $V_{\mathrm c}=T_{\mathrm c}V_mT_{\mathrm c}^T$, with $T_{\mathrm c}=(I_2,I_2)/\sqrt2$, ranges from $0.0553$ to $0.0554$. The squeezing $-10\log_{10}[2v_{\mathrm{c},-}(t)]$ is thus $9.55$--$9.56\,\mathrm{dB}$ below the vacuum variance $1/2$ throughout the cycle. The extrema at each pump ratio are given in Table~\ref{tab2}, and the stability check is shown in Supplemental Material Fig.~\suppref{figS5}(b).

	\begin{figure*}[t]
		\centering\includegraphics[width=.94\textwidth,height=.36\textheight,keepaspectratio]{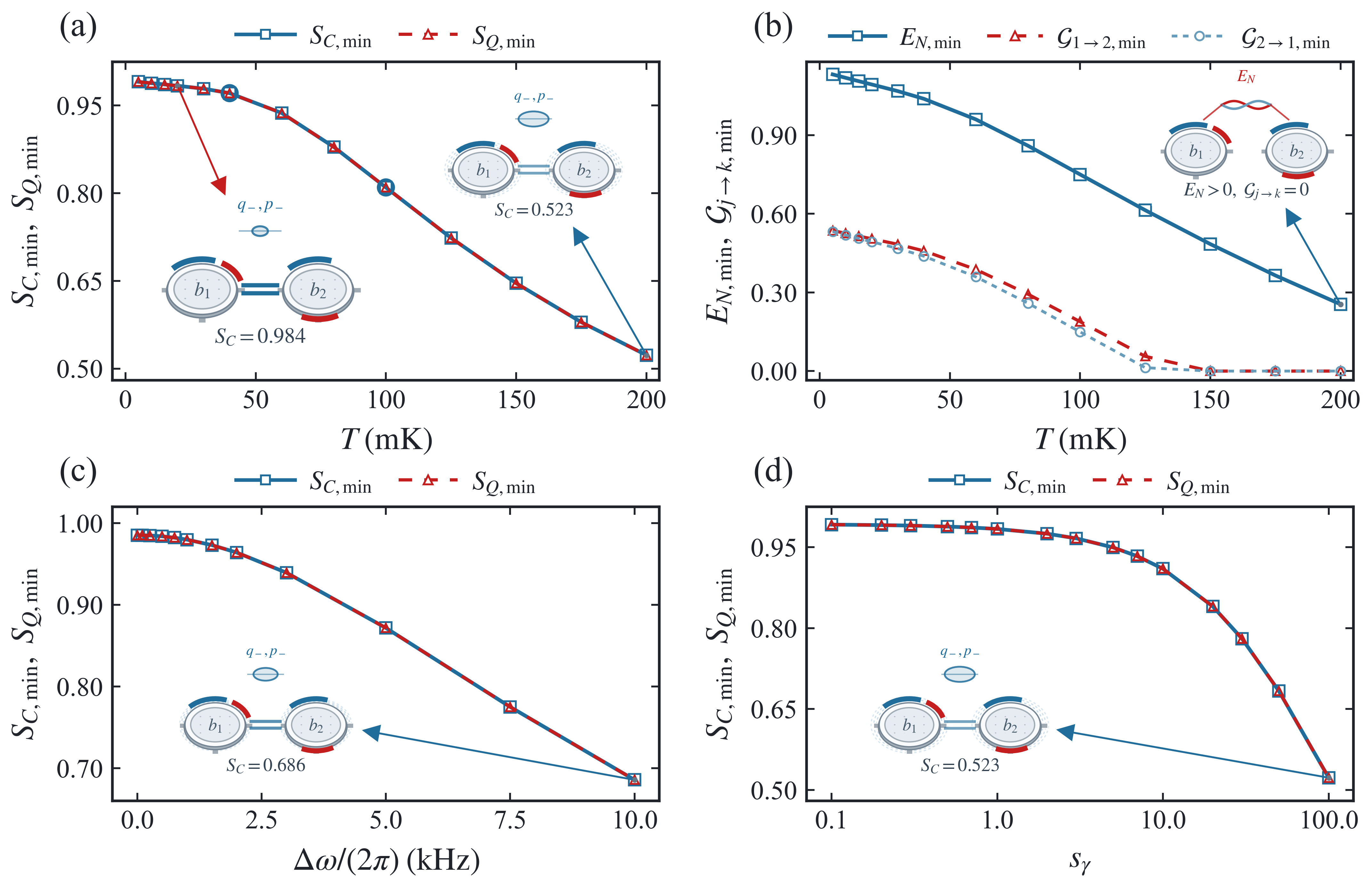}
		\caption{Thermal noise and mechanical asymmetry. (a,b) Temperature dependence with fixed pump and DC compensation, simultaneously including the mechanical and microwave thermal occupations. (c) Full frequency mismatch with fixed mean mechanical frequency and rebalanced DC compensation. (d) Common scaling of mechanical damping with fixed damping ratio, $s_\gamma=\gamma_j/\gamma_j^{\mathrm{ref}}$, with a logarithmic horizontal axis. The corresponding quality factors are $Q_1=3.067\times 10^6/s_\gamma$ and $Q_2=9.2\times 10^6/s_\gamma$.}
		\label{fig7}
	\end{figure*}

	\begin{table}[tb]
		\centering
		\setlength{\tabcolsep}{3pt}
		\caption{Periodic extrema with the blue pump off and at three blue-to-red enhanced coupling ratios $|G_+|/|G_-|$. The DC forces are rebalanced at each point, including the zero-ratio column. Each quantity takes its own extremum.}
		\label{tab2}
		\begin{ruledtabular}
			\begin{tabular}{lrrrr}
				Quantity & $0$ & $0.822$ & $0.94$ & $0.99$\\\hline
				$S_{C,\min}$ & $0.985$ & $0.984$ & $0.978$ & $0.930$\\
				$E_{N,\min}$ & $0$ & $1.093$ & $1.340$ & $0.746$\\
				$\mathcal G_{1\to2,\min}$ & $0$ & $0.504$ & $0.703$ & $0.164$\\
				$\mathcal G_{2\to1,\min}$ & $0$ & $0.493$ & $0.685$ & $0.143$\\
				$n_{\mathrm{d},\max}^{\mathrm{fl}}$ & $0.00754$ & $0.00825$ & $0.0113$ & $0.0379$\\
		\end{tabular}\end{ruledtabular}
	\end{table}

	In Fig.~\ref{fig7}(a,b), the pump, couplings, and DC compensation are fixed as the mechanical and microwave bath temperatures rise together. At $20\,\mathrm{mK}$, mechanical thermal noise contributes $55.6\%$ of the differential-mode occupation, as quantified in Supplemental Material Sec.~\suppref{sec:noise-budget}. Auxiliary Stokes heating and main-cavity vacuum fluctuations contribute $35.8\%$ and $8.6\%$, respectively. The auxiliary microwave thermal contribution is below $0.1\%$. At this temperature, mechanical thermal decoherence limits cooling of the differential mode~\cite{SeisNC2022}. As the temperature rises from $40$ to $100\,\mathrm{mK}$, $S_{C,\min}$ falls from $0.971$ to $0.810$. At $100\,\mathrm{mK}$ the auxiliary input has a thermal occupation $N_c\simeq0.090$. Through Eq.~\eqref{equ015}, it contributes $0.0903$ to the cycle-averaged differential-mode occupation, about four times the mechanical thermal contribution of $0.0231$. By $150\,\mathrm{mK}$, Gaussian steering vanishes in both directions throughout the cycle, while entanglement persists with $E_{N,\min}\simeq0.484$, consistent with the stricter condition for steering~\cite{KogiasPRL2015b}. The mechanical frequency-mismatch sweep keeps the mean frequency fixed and rebalances the DC force. In Fig.~\ref{fig7}(c), when $\Delta\omega/(2\pi)$ increases from $0.5\,\mathrm{kHz}$ to $1\,\mathrm{kHz}$ and $10\,\mathrm{kHz}$, $S_{C,\min}$ decreases from about $0.984$ to $0.98$ and $0.686$. The frequency difference mixes the common and differential modes, causing common-mode fluctuations to enter the differential mode. In Fig.~\ref{fig7}(d), when both mechanical damping rates increase tenfold, the synchronization measure drops to about $0.91$; all calculated points are stable. The temperature scan at $200\,\mathrm{mK}$ and the damping scan at $s_\gamma=100$ both give $S_{C,\min}\simeq0.523$ because the periodic maximum of $n_{\mathrm{d}}^{\mathrm{fl}}$ is about $0.456$ in each case and the mean error is negligible. In the temperature scan the auxiliary input occupation reaches $N_c\simeq0.403$. In the damping scan the bath occupations retain their $20\,\mathrm{mK}$ values, but the larger $\gamma_j$ increase the mechanical thermal diffusion.

	\begin{table*}[t]
		\centering\small
		\caption{Experimental design basis for the reference working point. Each row specifies its measurement conditions, compensation protocol, or noise budget. The force-noise budget is the difference between the design limit $n_{\mathrm{d},\max}^{\mathrm{fl}}=0.01$ and the reference value without added force noise.}
		\label{tab:requirements}
		\begin{ruledtabular}
			\begin{tabular}{@{}p{.19\linewidth}p{.36\linewidth}p{.37\linewidth}@{}}
				\textcell{Factor} & \textcell{Continuous response or design value} & \textcell{Condition and meaning}\\\hline
				\textcell{Main-cavity coupling symmetry} & \textcell{For mismatch $1\%,2\%,3\%$, $S_{C,\min}\simeq 0.98,0.968,0.949$} & \textcell{Incident pump fixed, DC force rebalanced point by point; mainly increases the periodic mean-motion error}\\
				\textcell{Quasi-static differential bias} & \textcell{Fractional drifts $\delta f_{\mathrm{d}}/|f_{\mathrm{d}}^*|$ of $0.1\%,0.3\%,1\%$ give $S_{C,\min}\simeq 0.984,0.983,0.971$} & \textcell{Pump and other parameters fixed; no rebalancing after the deviation is applied}\\
				\textcell{Phase-space readout} & \textcell{Critical efficiency for two-way steering over the whole period is about $0.69$} & \textcell{Symmetric vacuum-loss model; actual amplification chain must include measured noise}\\
				\textcell{Force noise at the mechanical frequency} & \textcell{Two-sided spectral amplitude about $4.3\times 10^{-19}\,\mathrm{N}/\sqrt{\mathrm{Hz}}$} & \textcell{$m_j=70\,\mathrm{pg}$, extra differential-mode occupation budget $1.752\times 10^{-3}$}\\
				\textcell{Thermal environment} & \textcell{At $150\,\mathrm{mK}$, steering is zero while $E_{N,\min}\simeq 0.484$} & \textcell{Pump and DC force fixed; mechanical and microwave thermal occupations updated simultaneously}\\
		\end{tabular}\end{ruledtabular}
	\end{table*}
	\begin{table*}[t]
		\centering\small
		\caption{Related mechanical reservoir engineering schemes. The last two columns identify the reservoir channels and their relation to the present scheme.}
		\label{tab3}
		\setlength{\tabcolsep}{4pt}
		\begin{ruledtabular}
			\begin{tabular}{@{}p{.15\linewidth}p{.19\linewidth}p{.18\linewidth}p{.16\linewidth}p{.22\linewidth}@{}}
				\textcell{Scheme} & \textcell{Reservoir and drive} & \textcell{Main observables} & \textcell{Extra differential-mode reservoir} & \textcell{Relation to this paper}\\\hline
				\textcell{Kronwald et al.~\cite{KronwaldPRA2013a}} & \textcell{Single cavity, single mechanical mode, two-tone drive} & \textcell{Mechanical squeezing above $3\,\mathrm{dB}$} & \textcell{None} & \textcell{Dissipative mechanism of common-mode squeezing}\\
				\textcell{Woolley and Clerk~\cite{WoolleyPRA2014a}} & \textcell{Single cavity, two mechanical modes, multitone drive} & \textcell{Two-mode squeezing and entanglement} & \textcell{No separate auxiliary cavity} & \textcell{One cavity can cool mechanical collective combinations}\\
				\textcell{Ockeloen-Korppi et al.~\cite{Ockeloen-korppiN2018a}} & \textcell{Microwave electromechanical experiment, single cavity with two mechanical modes} & \textcell{Steady-state mechanical entanglement} & \textcell{No separate auxiliary cavity} & \textcell{Dissipative mechanical entanglement confirmed by experiment}\\
				\textcell{Liao et al.~\cite{LiaoPRA2020}} & \textcell{Two cavities with two mechanical modes, one four-tone drive per cavity} & \textcell{Mechanical squeezing and directional steering} & \textcell{Two engineered reservoirs with multitone drives} & \textcell{Directional steering through two engineered reservoirs}\\
				\textcell{Guo et al.~\cite{GuoPRR2023}} & \textcell{Single cavity with two mechanical modes, two-tone drive} & \textcell{Entanglement and mechanical steering} & \textcell{No separate auxiliary cavity} & \textcell{Two Bogoliubov dissipation routes with a single reservoir}\\
				\textcell{This paper} & \textcell{Two-tone main cavity, opposite-sign auxiliary cavity, and DC compensation} & \textcell{Common forced motion, relative error, entanglement, and two-way steering} & \textcell{Yes, the auxiliary cavity acts directly on the differential mode} & \textcell{Identifies each process through turn-off, rebalancing, and mismatch comparisons}\\
		\end{tabular}\end{ruledtabular}
	\end{table*}

	\section{Discussion}
	\label{sec:discussion}
	The pump controls influence more than one observable. Increasing the blue-to-red ratio from $0.822$ to $0.94$ improves common-mode squeezing and increases the differential-mode occupation. Near $0.99$, the reduced stability margin slows relaxation. The auxiliary pump changes both the cooling rate and the mean radiation force. Comparing fixed and rebalanced DC settings in Table~\ref{tab:controls} separates the mean-force effect from the change in differential-mode occupation.

	Experimental implementation requires separate control of system errors and readout errors. Amplitude mismatch between the two arms of the main cavity makes the main cavity act directly on the differential mode. Rebalancing the DC force removes the static component and leaves the oscillating differential force. With DC rebalancing for coupling mismatches of $1\%$, $2\%$, and $3\%$, $S_{C,\min}$ is about $0.98$, $0.968$, and $0.949$, respectively, while fluctuation synchronization stays near $0.984$. The decrease in $S_C$ is dominated by the mismatch of the periodic mean orbits. For a $5\%$ imbalance between the auxiliary-cavity arms, $S_{C,\min}\simeq 0.982$ after DC rebalancing at fixed differential-mode coupling. Under fixed pumping, when the differential DC force deviation reaches $0.1\%$, $0.3\%$, and $1\%$ of the reference differential compensation, $S_{C,\min}$ is about $0.984$, $0.983$, and $0.971$, respectively. Supplemental Material Sec.~\suppref{sec:experimental} defines the coupling mismatch and differential bias drift.

	The mechanical readout efficiency in Fig.~\suppref{figS5}(a) affects the observability of quantum correlations. Under the symmetric vacuum-loss model, two-way steering over the whole period requires an efficiency above about $0.69$; at efficiency $0.5$, $E_{N,\min}\simeq 0.29$ and both Gaussian steering measures are zero. Actual measurement also requires calibration of the two-path gain, phase, transduction coefficients, and the noise added by the HEMT amplifier, and sideband mixing in multitone readout must also be included~\cite{QiuPRA2019}. Table~\ref{tab:requirements} gives calibration and readout requirements from the continuous error response. Force noise near the mechanical frequency increases the differential-mode occupation, whereas quasi-static DC drift shifts the orbit centers. These effects enter the fluctuation and mean-motion error budgets, respectively.

	Table~\ref{tab3} places this paper in the framework of existing reservoir engineering. Single-cavity two-tone dissipative squeezing and reservoir engineering of two mechanical modes have laid the relevant foundation~\cite{KronwaldPRA2013a,WoolleyPRA2014a,Ockeloen-korppiN2018a}, and two-cavity engineered reservoirs and two-Bogoliubov-mode dissipation routes have also been used to control mechanical steering~\cite{LiaoPRA2020,GuoPRR2023}. The distinct feature of the present scheme is a red-sideband auxiliary drive that acts directly on the differential mode. Its opposite-sign coupling makes differential cooling a separate control from the two-tone common-mode interaction. The Stokes contribution in the noise budget quantifies the heating associated with the finite sideband resolution of this cooling channel.

	Both the optomechanical scheme of Liao et al.~\cite{LiaoPRA2020} and the present electromechanical circuit use two lossy cavities to control two mechanical oscillators. In the optomechanical scheme, a four-tone laser drive on each of the two cavities, which are coupled by photon tunneling, engineers the interactions that cool two mechanical Bogoliubov modes. The resulting two-mode squeezed mechanical state can exhibit one-way steering when the mechanical damping rates are unequal. In the present circuit, the opposite signs of the auxiliary electromechanical couplings allow a single red-sideband microwave tone to cool the mechanical differential mode directly. The red and blue tones in the main cavity drive the common mean motion and squeeze its fluctuations, while the DC forces align the mean orbit centers. This three-tone configuration allows differential-mode cooling and common-mode squeezing to be controlled separately, as shown by the pump-off tests in Table~\ref{tab:controls}.

	A device test can calibrate the two mechanical responses against a common phase reference and use Eq.~\eqref{equ001} to reconstruct how each cavity couples to the common and differential coordinates. Varying the auxiliary detuning, pump strengths, and DC biases then probes the corresponding contributions to the relative error. To extend the startup analysis beyond Gaussian linearization, future calculations can include higher-order fluctuation terms and measured pump phase noise.

	\section{Summary}
	\label{sec:summary}
	In summary, we used four-mode startup dynamics and a Floquet--Lyapunov periodic solution to identify the controls that align the motion of two unequal mechanical oscillators and prepare their quantum correlations. The main-cavity intensity beat drives the common orbit, DC compensation aligns the centers of the two mean orbits, and auxiliary dissipation reduces differential-mode noise. Removing auxiliary cooling increases the relative error even after rebalancing. Removing the blue pump takes the system to a stationary, low-relative-noise state with zero entanglement and Gaussian steering, identifying common-mode squeezing as the resource that supports those correlations together with differential-mode cooling. The mismatch and bias-drift calculations translate this division of control into calibration requirements for the cavities and electrodes. These results give mechanical networks a design principle in which the targeted mean motion and fluctuation properties determine the choice of collective drive and dissipation channels.

	\section*{Acknowledgments}
	This work was supported by the Natural Science Foundation of Jilin Province (Grant No. 20240101013JC), the National Natural Science Foundation of China (Grant Nos. 62475226, 62101479, 62665015, 62671543, and 12375020), and the Young Talents Support Project of the Association of Science and Technology of Jilin Province (Grant No. QT202425).

	\section*{Data Availability}
	The numerical data that support the findings of this article are available from the corresponding authors upon reasonable request.

	\section*{Conflicts of Interest}
	The authors declare no competing interests.

	\bibliographystyle{apsrev4-2-title}
	\bibliography{paper_refs}
\end{document}

\maketitle

	\section{Numerical implementation and periodic covariance}
	\label{sec:audit}

	The reference calculation uses the mechanical and cavity parameters of main-text Table~I. We find the periodic mean orbit and the static compensation self-consistently over $\mathcal T=2\pi/\Omega$. The effective calculation keeps the harmonics of the main-cavity field through order 8 at the reference point and through order 10 in the pump-parameter calculations. The periodic covariance is obtained from the discrete Lyapunov fixed point of the one-period map. The reference time-domain solution uses DOP853 with relative tolerance $2\times10^{-12}$, absolute tolerance one tenth of the relative tolerance, and maximum step $\mathcal T/128$.

	The empty-cavity startup begins with vacuum in both cavities and with independent thermal mechanical fluctuations about the DC equilibrium. The nonlinear mean equations drive the time-dependent four-mode covariance equation. Its basis groups the $(X_\mu,Y_\mu)$ quadratures of cavities $a,c$, followed by $(\delta q_j,\delta p_j)$ for oscillators $1,2$. The drift blocks of the two cavities and their couplings to the mechanics have the same form as in the main text for the main cavity, with the coupling strengths appropriate to each cavity. The diffusion blocks are $\kappa_\mu(N_\mu+1/2)I_2$ for each cavity and $\gamma_j(n_j+1/2)I_2$ for each oscillator. The mechanical observables use the last four rows and columns of the covariance. Periodic minima from direct startup propagation are evaluated over one period beginning at $300\,\mu\mathrm{s}$.

	\begin{figure}[tbp]
		\centering\includegraphics[width=.92\linewidth,height=.53\textheight,keepaspectratio]{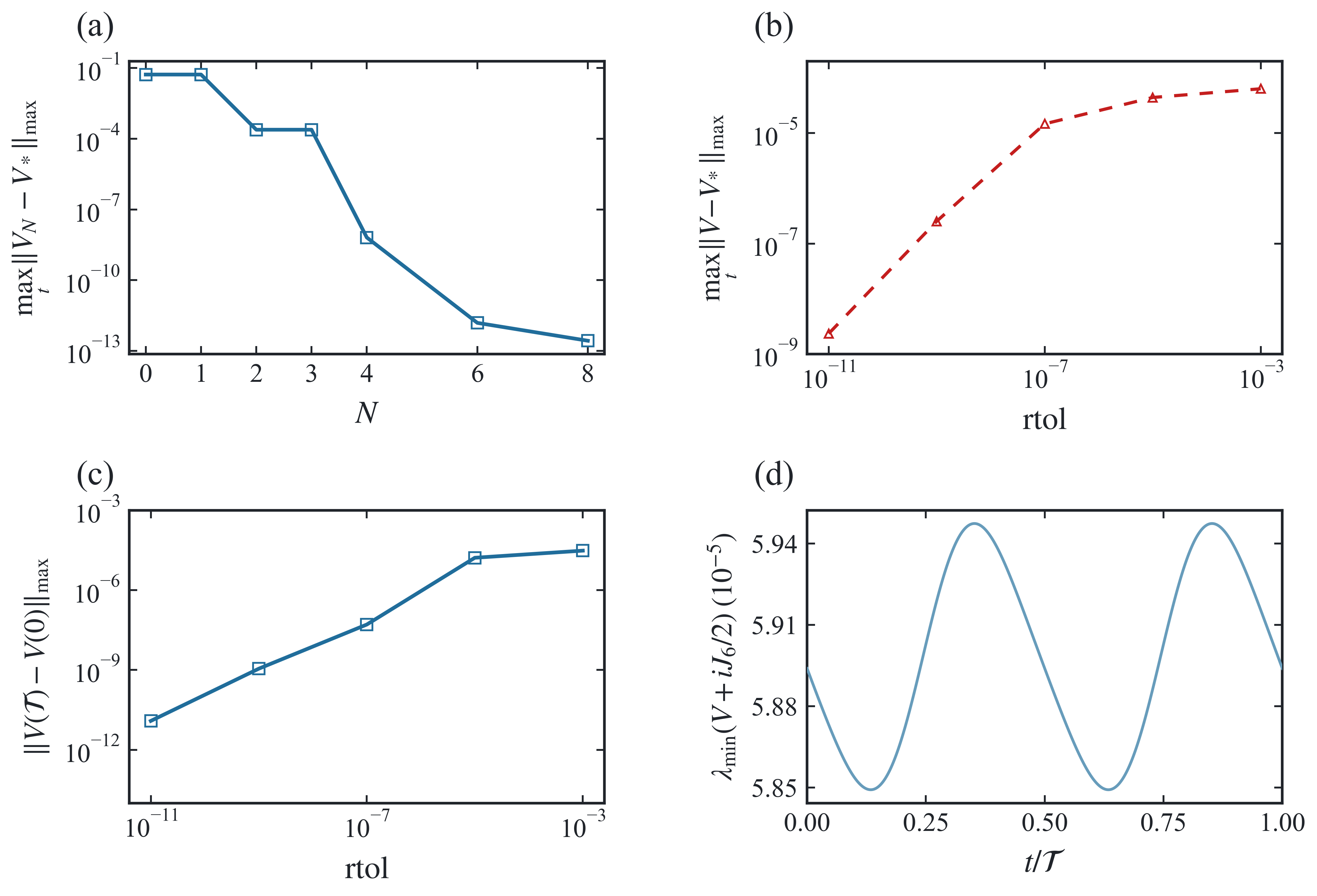}
		\caption{Numerical checks of the periodic Gaussian calculation. (a) Harmonic truncation error of the covariance. (b) Maximum component error relative to the reference periodic covariance under different relative integration tolerances. (c) Closure error after directly advancing one period. (d) Minimum eigenvalue of $V+iJ_6/2$ within the reference period.}
		\label{fig8}
	\end{figure}

	Figure~\ref{fig8} compares the time-domain result with an independent Fourier solution of the covariance equation~\cite{PietikainenNJP2020c}. Here $N$ is the highest retained covariance harmonic, with indices from $-N$ to $N$. Including the fourth harmonic reduces the maximum component difference to below $10^{-8}$. Tightening the time-domain tolerance reduces both the component difference and the one-period closure error. The positive minimum eigenvalue of $V+iJ_6/2$ confirms that the reference covariance obeys the uncertainty relation throughout the period. Here $J_6=\operatorname{diag}(J_2,J_2,J_2)$, where $J_2=\bigl(\begin{smallmatrix}0&1\\-1&0\end{smallmatrix}\bigr)$ is the single-mode symplectic block.

	\section{Auxiliary pump and initial-state dependence}

	\begin{figure}[tbp]
		\centering\includegraphics[width=.74\linewidth,height=.43\textheight,keepaspectratio]{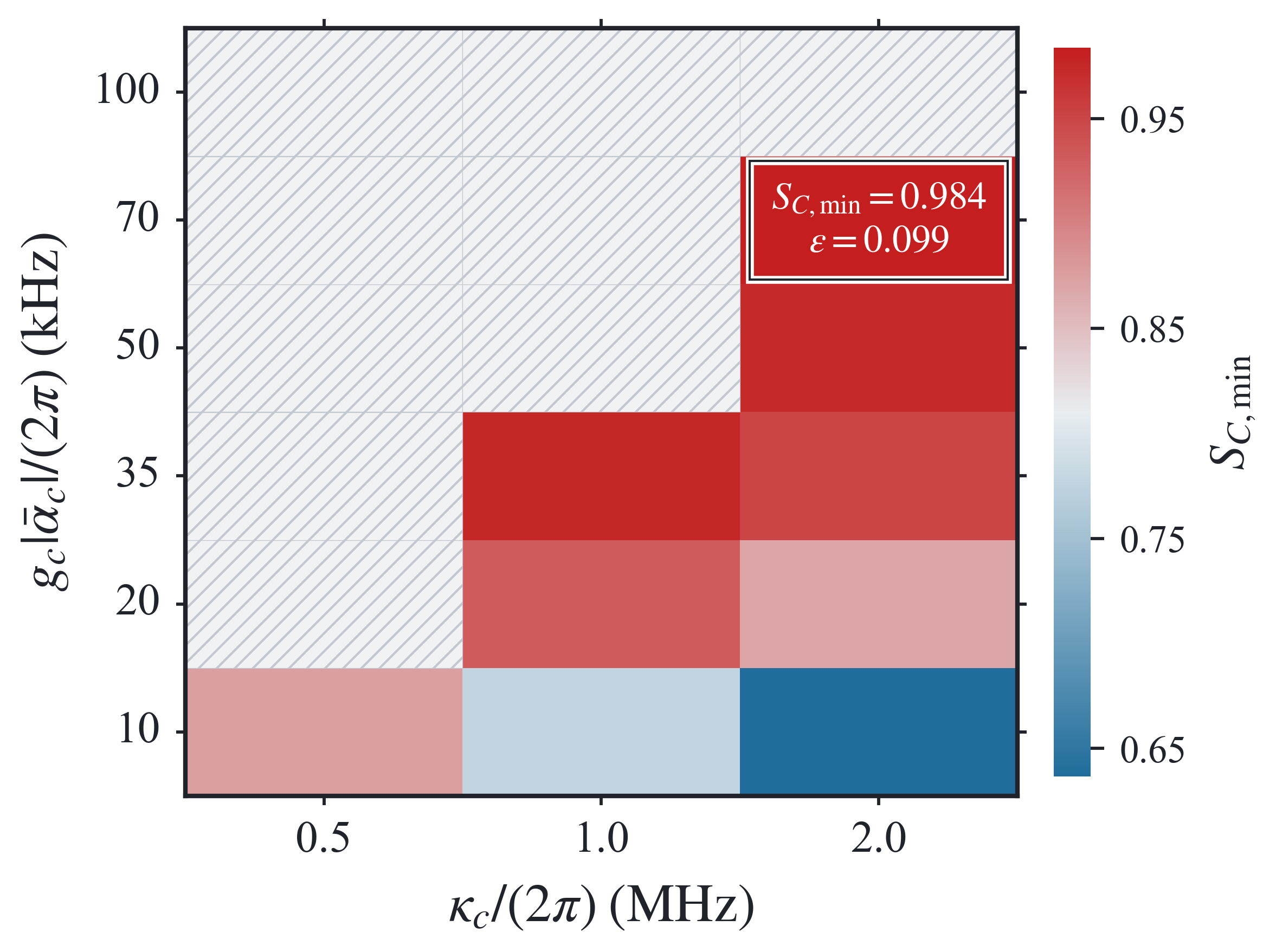}
		\caption{Choice of auxiliary cavity linewidth and pump. The color shows the periodic synchronization minimum $S_{C,\min}$ for discrete working points satisfying $\epsilon=|G_{\mathrm d}|/(\kappa_c/2)\le0.1$; hatched cells show combinations outside the weak-coupling screening condition. The box marks the reference working point, and its $S_{C,\min}$ and $\epsilon$ are given inside the box.}
		\label{fig10}
	\end{figure}

	The auxiliary linewidth sets the reservoir memory time and the cooling rate at a fixed enhanced coupling. Near the red sideband, $\Gamma_-\simeq4|G_{\mathrm d}|^2/\kappa_c$, so increasing $\kappa_c$ shortens the memory time and reduces the cooling rate. Figure~\ref{fig10} shows this trade-off with the DC force rebalanced at each working point. For example, at $g_c|\langle\alpha_c\rangle_{\mathcal T}|/(2\pi)=35\,\mathrm{kHz}$, increasing $\kappa_c/(2\pi)$ from $1$ to $2\,\mathrm{MHz}$ reduces $S_{C,\min}$ from about $0.98$ to $0.95$.

	\begin{figure}[tbp]
		\centering\includegraphics[width=.92\linewidth,height=.53\textheight,keepaspectratio]{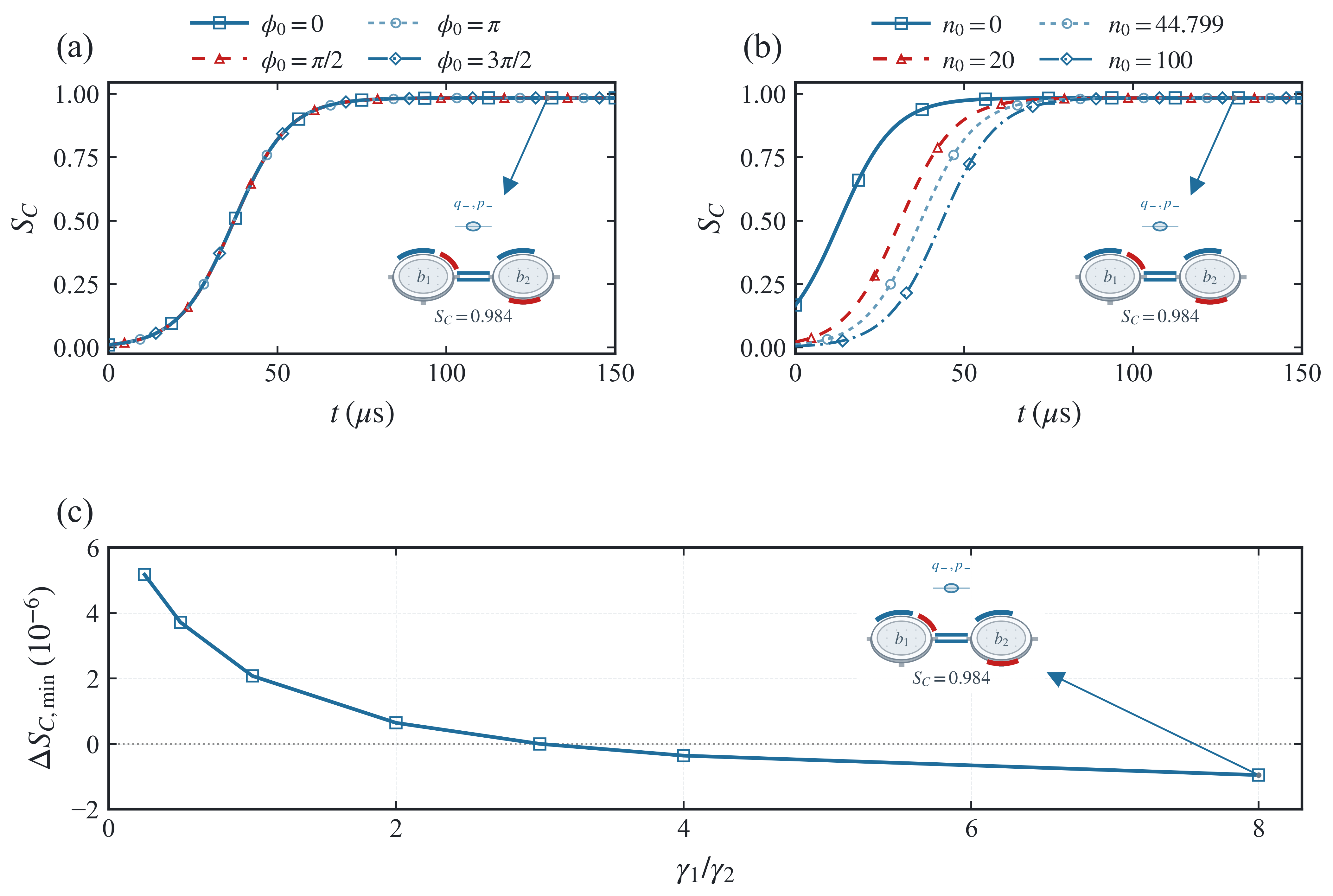}
		\caption{Initial state and damping asymmetry. (a) Different overall periodic starting phases, with the relative phase of the red and blue pumps fixed. (b) Different initial mean mechanical phonon occupations $n_0$, with the same final thermal baths. (c) Change $\Delta S_{C,\min}$ from the value at $\gamma_1/\gamma_2=3$, with fixed total mechanical damping. The schematic is labeled with the absolute $S_C$. The first two panels use the mean-offset and Gaussian-fluctuation model on a pre-established periodic working point.}
		\label{fig11}
	\end{figure}

	Figure~\ref{fig11}(a) shows that changing the starting phase on the pre-established periodic background has little effect on the reference relaxation. In Fig.~\ref{fig11}(b), a higher initial occupation lowers the initial $S_C$, and all trajectories approach the same periodic state when they evolve under the same final baths. Figure~\ref{fig11}(c) changes the damping ratio at fixed $(\gamma_1+\gamma_2)/(2\pi)=4\,\mathrm{Hz}$ with DC rebalancing. The periodic synchronization changes little because the two mechanical bath occupations are close and their total thermal-noise injection is nearly constant.

	\section{Startup and differential-mode noise}

	\subsection{Phase diagnostic and startup transient}
	\label{sec:phase-startup}

	The relative phase variance in main-text Fig.~3(e) is $\sigma_{\phi_1-\phi_2}^2=\bm w^TV_m\bm w$, evaluated along the mean orbit, with
	\begin{equation}
		\bm w=\left(-\frac{\bar p_1}{R_1^2},\frac{\bar q_1}{R_1^2},
		\frac{\bar p_2}{R_2^2},-\frac{\bar q_2}{R_2^2}\right)^T,
		\qquad R_j^2=\bar q_j^2+\bar p_j^2.
	\end{equation}
	We use this first-order phase estimate on the finite-amplitude reference orbit. In the empty-cavity calculation, fixing the cavity detuning and retaining the field buildup still gives a peak displacement of about $700$ in dimensionless quadratures. Substituting the established periodic cavity field reduces the peak to about $22$. This comparison isolates the near-resonant force from interference between the decaying field transient and the two pump harmonics.

	\begin{figure}[tbp]
		\centering\includegraphics[width=.84\linewidth,height=.49\textheight,keepaspectratio]{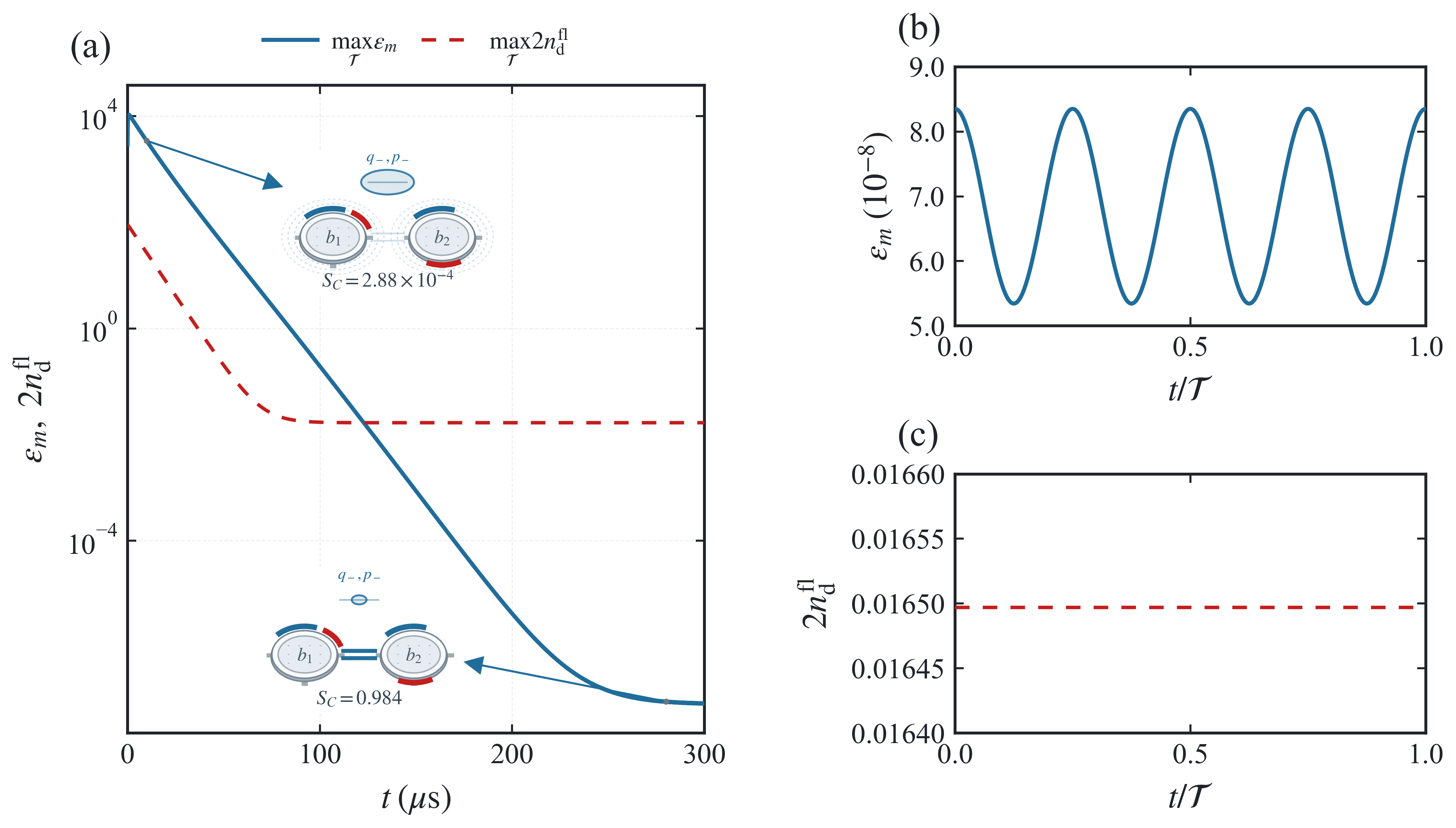}
		\caption{Decomposition of synchronization error. (a) Maxima of the mean error $\varepsilon_m$ and the excess differential-mode fluctuation error $2n_{\mathrm d}^{\mathrm{fl}}$ within successive drive periods after pump turn-on. (b,c) The two types of error in the effective three-mode reference periodic state, using different vertical-axis scales.}
		\label{fig12}
	\end{figure}

	The error decomposition in Fig.~\ref{fig12} uses $S_C^{-1}-1=\varepsilon_m+2n_{\mathrm d}^{\mathrm{fl}}$~\cite{MariPRL2013a}. After the pumps are switched on, the differential fluctuations cool while the force imbalance drives relative mean motion. The slower decay of the mean error accounts for the delayed recovery of $S_C$. On the reference periodic orbit, the fluctuation contribution is about $0.0165$ and dominates the total error.

	\subsection{Sources of differential-mode fluctuations}
	\label{sec:noise-budget}

	The source decomposition uses the covariance above vacuum, $W=V-I_6/2$, where $V$ is the three-mode covariance. The $4\times4$ mechanical subblock of $W$ is denoted by $W_m$. At fixed reference drift, the source of $W$ is $\mathsf D_3+(A_3+A_3^T)/2$. The mechanical contributions from the local thermal baths are set by $\gamma_j n_j$, and the auxiliary Stokes and thermal sources are proportional to $\Gamma_+P_{\mathrm d}$ and $(\Gamma_-+\Gamma_+)N_cP_{\mathrm d}$, respectively. The main-cavity thermal term and the vacuum contribution of its periodic coupling account for the other sources. For each source we solve the same periodic Lyapunov problem and average $\Tr(T_{\mathrm d}W_mT_{\mathrm d}^T)/2$ over a period. At $20\,\mathrm{mK}$, the dominant sources are mechanical thermal noise and auxiliary Stokes heating.

	\section{Readout, coupling imbalance, and bias calibration}
	\label{sec:experimental}

	\begin{figure}[tbp]
		\centering\includegraphics[width=.93\linewidth,height=.40\textheight,keepaspectratio]{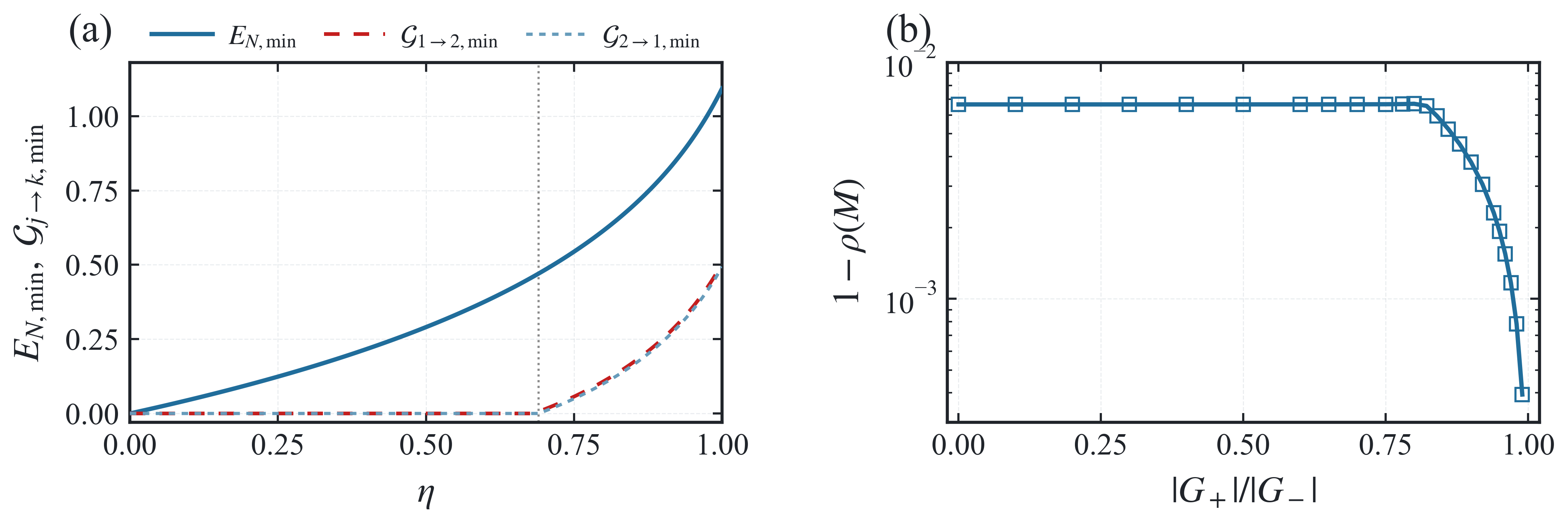}
		\caption{Equivalent readout and periodic stability. (a) Periodic minima of entanglement and two-way steering after the two local modes experience the same vacuum loss; the vertical line marks the critical efficiency for two-way steering. (b) Floquet stability margin of the pump-ratio scan used in main-text Fig.~6(c,d).}
		\label{figS5}
	\end{figure}

	Figure~\ref{figS5}(a) uses the same readout efficiency for both oscillators. The symbol $\eta$ in that panel denotes the readout efficiency, and the covariance after loss is $V_\eta=\eta V_m+(1-\eta)I_4/2$. In this vacuum-loss model, steering in both directions persists over the full period above an efficiency of about $0.69$. Figure~\ref{figS5}(b) shows that, as the blue and red couplings approach equality, the stability margin $1-\rho(M)$ decreases and relaxation slows.

	The main-cavity arm imbalance is defined by $g_{a1,2}=g_a(1\pm\epsilon_a/2)$. It adds a coupling $\epsilon_a g_a/\sqrt2$ to the differential mode. Rebalancing the static force removes the average differential force, while the oscillating part of the radiation force still increases the mean error. For the auxiliary-cavity imbalance at fixed differential coupling, we use $g_{c1}=g_c(1+\epsilon_c/2)$ and $g_{c2}=-g_c(1-\epsilon_c/2)$ and project onto the resulting auxiliary coupling vector.

	For differential DC drift, the reference coefficient is $f_{\mathrm d}^*=(f_1^*-f_2^*)/\sqrt2$. We vary $f_1$ and $f_2$ by $+\delta f_{\mathrm d}/\sqrt2$ and $-\delta f_{\mathrm d}/\sqrt2$, respectively, with the pumps fixed. The fractional drift is $\delta f_{\mathrm d}/|f_{\mathrm d}^*|$. Force calibration uses $F_{j,\mathrm{dc}}=-\hbar f_j/x_{\mathrm{zpf},j}=\tfrac12 C'_jV_{j,\mathrm{dc}}^2$, where $C'_j$ is the signed capacitance gradient. Force noise near the mechanical frequency injects differential-mode occupation. For nearly equal zero-point displacements, the added occupation is $x_{\mathrm{zpf}}^2 S_{F_{\mathrm d}}^{(2)}(\Omega/2\pi)/(\hbar^2\Gamma)$, with $S_{F_{\mathrm d}}^{(2)}$ the two-sided force spectrum in $\mathrm{N^2/Hz}$. With $m_j=70\,\mathrm{pg}$, $x_{\mathrm{zpf}}\simeq3.61\,\mathrm{fm}$ and $\Gamma\simeq1.23\times10^5\,\mathrm{s}^{-1}$, an added occupation budget of $1.752\times10^{-3}$ gives a spectral amplitude of about $4.3\times10^{-19}\,\mathrm{N}/\sqrt{\mathrm{Hz}}$.
	
	\bibliographystyle{apsrev4-2-title}
	\bibliography{paper_refs}

%% file: supplement-labels.tex
\makeatletter
\@namedef{r@supp-sec:audit}{{1}{1}{}{}{}}
\@namedef{r@supp-fig8}{{S1}{2}{}{}{}}
\@namedef{r@supp-fig10}{{S2}{2}{}{}{}}
\@namedef{r@supp-fig11}{{S3}{3}{}{}{}}
\@namedef{r@supp-fig12}{{S4}{4}{}{}{}}
\@namedef{r@supp-sec:phase-startup}{{3.1}{4}{}{}{}}
\@namedef{r@supp-sec:noise-budget}{{3.2}{4}{}{}{}}
\@namedef{r@supp-figS5}{{S5}{5}{}{}{}}
\@namedef{r@supp-sec:experimental}{{4}{5}{}{}{}}
\makeatother